\documentclass[twocolumn]{aastex631}
\usepackage{amsmath,amssymb,mathrsfs,multirow,booktabs}
\setcitestyle{numbers,square,comma}
\makeatletter
\AtBeginDocument{\setcitestyle{numbers,square,comma}%
  \def\NAT@sort{1}\def\NAT@cmprs{1}}
\makeatother
\shorttitle{Energetic-Particle Injections into the Solar Wind}
\shortauthors{Chen et al.}
\makeatletter
\def\frontmatter@authorformat{\normalfont\fontsize{9}{11}\selectfont
  \parskip=0pt\centering}
\makeatother

\providecommand\apjl{Astrophys. J. Lett.}     % Astrophysical Journal, Letters 
\providecommand\apjs{Astrophys. J. Suppl.}%    % Astrophysical Journal, Supplement 
\providecommand\aap{Astron. Astrophys.}%     % Astronomy and Astrophysics 
\begin{document}

\title{Numerous Energetic-Particle Injections into the Solar Wind}
\correspondingauthor{Bin Chen}
\email{bin.chen@njit.edu}

\author[0000-0002-0660-3350]{Bin Chen\textsuperscript{*}}
\affiliation{Center for Solar-Terrestrial Research, New Jersey Institute of Technology, Newark, 07102, NJ, USA}

\author[0000-0002-2325-5298]{Surajit Mondal}
\affiliation{Center for Solar-Terrestrial Research, New Jersey Institute of Technology, Newark, 07102, NJ, USA}

\author[0000-0002-2633-3562]{Meiqi Wang}
\affiliation{Center for Solar-Terrestrial Research, New Jersey Institute of Technology, Newark, 07102, NJ, USA}

\author[0000-0001-6855-5799]{Peijin Zhang}
\affiliation{Center for Solar-Terrestrial Research, New Jersey Institute of Technology, Newark, 07102, NJ, USA}
\affiliation{University Corporation for Atmospheric Research, Boulder, 80301, CO, USA}

\author[0000-0003-2520-8396]{Dale E. Gary}
\affiliation{Center for Solar-Terrestrial Research, New Jersey Institute of Technology, Newark, 07102, NJ, USA}

\author{Anastasia Kuske}
\affiliation{Center for Solar-Terrestrial Research, New Jersey Institute of Technology, Newark, 07102, NJ, USA}

\author[0000-0003-1759-4354]{Cooper Downs}
\affiliation{Predictive Science Inc., San Diego, 92121, CA, USA}

\author[0000-0003-2872-2614]{Sijie Yu}
\affiliation{Center for Solar-Terrestrial Research, New Jersey Institute of Technology, Newark, 07102, NJ, USA}

\author[0000-0002-0978-8127]{Christina Cohen}
\affiliation{Space Radiation Laboratory, California Institute of Technology, Pasadena, 91125, CA, USA}

\author[0000-0003-2846-2453]{Gelu Nita}
\affiliation{Center for Solar-Terrestrial Research, New Jersey Institute of Technology, Newark, 07102, NJ, USA}

\author[0000-0002-7083-4049]{Gregg Hallinan}
\affiliation{Cahill Center for Astronomy and Astrophysics, California Institute of Technology, Pasadena, 91125, CA, USA}

\author[0000-0003-2238-2698]{Marin Anderson}
\affiliation{Owens Valley Radio Observatory, California Institute of Technology, Big Pine, 93513, CA, USA}
\affiliation{Jet Propulsion Laboratory, California Institute of Technology, Pasadena, 91011, CA, USA}

\author[0000-0002-8475-2036]{Judd D. Bowman}
\affiliation{School of Earth and Space Exploration, Arizona State University, Tempe, 85287, AZ, USA}

\author[0000-0003-4980-2736]{Ruby Byrne}
\affiliation{Cahill Center for Astronomy and Astrophysics, California Institute of Technology, Pasadena, 91125, CA, USA}
\affiliation{Owens Valley Radio Observatory, California Institute of Technology, Big Pine, 93513, CA, USA}

\author{Morgan Catha}
\affiliation{Owens Valley Radio Observatory, California Institute of Technology, Big Pine, 93513, CA, USA}

\author[0000-0002-1810-6706]{Xingyao Chen}
\affiliation{Center for Solar-Terrestrial Research, New Jersey Institute of Technology, Newark, 07102, NJ, USA}

\author[0000-0001-7754-0804]{Sherry Chhabra}
\affiliation{Center for Solar-Terrestrial Research, New Jersey Institute of Technology, Newark, 07102, NJ, USA}
\affiliation{George Mason University, Fairfax, 22030, VA, USA}

\author{Larry D'Addario}
\affiliation{Cahill Center for Astronomy and Astrophysics, California Institute of Technology, Pasadena, 91125, CA, USA}
\affiliation{Owens Valley Radio Observatory, California Institute of Technology, Big Pine, 93513, CA, USA}

\author[0000-0001-5397-5969]{Ivey Davis}
\affiliation{Cahill Center for Astronomy and Astrophysics, California Institute of Technology, Pasadena, 91125, CA, USA}
\affiliation{Owens Valley Radio Observatory, California Institute of Technology, Big Pine, 93513, CA, USA}

\author[0000-0003-1407-0141]{Jayce Dowell}
\affiliation{University of New Mexico, Albuquerque, 87131, NM, USA}

\author[0009-0007-6418-2498]{Katherine Elder}
\affiliation{School of Earth and Space Exploration, Arizona State University, Tempe, 85287, AZ, USA}

\author{Charlie Harnach}
\affiliation{Owens Valley Radio Observatory, California Institute of Technology, Big Pine, 93513, CA, USA}

\author[0000-0002-8191-3885]{Greg Hellbourg}
\affiliation{Cahill Center for Astronomy and Astrophysics, California Institute of Technology, Pasadena, 91125, CA, USA}
\affiliation{Owens Valley Radio Observatory, California Institute of Technology, Big Pine, 93513, CA, USA}

\author[0000-0003-0216-1417]{Jack Hickish}
\affiliation{Real-Time Radio Systems Ltd, Bournemouth, BH6 3LU, Dorset, UK}

\author{Rick Hobbs}
\affiliation{Owens Valley Radio Observatory, California Institute of Technology, Big Pine, 93513, CA, USA}

\author{David Hodge}
\affiliation{Cahill Center for Astronomy and Astrophysics, California Institute of Technology, Pasadena, 91125, CA, USA}

\author[0009-0001-9081-036X]{Mark Hodges}
\affiliation{Owens Valley Radio Observatory, California Institute of Technology, Big Pine, 93513, CA, USA}

\author[0000-0003-4267-6108]{Yuping Huang}
\affiliation{Cahill Center for Astronomy and Astrophysics, California Institute of Technology, Pasadena, 91125, CA, USA}
\affiliation{Owens Valley Radio Observatory, California Institute of Technology, Big Pine, 93513, CA, USA}

\author[0000-0001-8061-2207]{Andrea Isella}
\affiliation{Department of Physics and Astronomy, Rice University, Houston, 77005, TX, USA}

\author[0000-0002-0917-2269]{Daniel C. Jacobs}
\affiliation{School of Earth and Space Exploration, Arizona State University, Tempe, 85287, AZ, USA}

\author{Ghislain Kemby}
\affiliation{Owens Valley Radio Observatory, California Institute of Technology, Big Pine, 93513, CA, USA}

\author{John T. Klinefelter}
\affiliation{Owens Valley Radio Observatory, California Institute of Technology, Big Pine, 93513, CA, USA}

\author[0000-0002-2950-2974]{Matthew Kolopanis}
\affiliation{School of Earth and Space Exploration, Arizona State University, Tempe, 85287, AZ, USA}

\author[0000-0003-1226-118X]{Nikita Kosogorov}
\affiliation{Cahill Center for Astronomy and Astrophysics, California Institute of Technology, Pasadena, 91125, CA, USA}
\affiliation{Owens Valley Radio Observatory, California Institute of Technology, Big Pine, 93513, CA, USA}

\author[0000-0002-5959-1285]{James Lamb}
\affiliation{Owens Valley Radio Observatory, California Institute of Technology, Big Pine, 93513, CA, USA}

\author[0000-0002-4119-9963]{Casey Law}
\affiliation{Cahill Center for Astronomy and Astrophysics, California Institute of Technology, Pasadena, 91125, CA, USA}
\affiliation{Owens Valley Radio Observatory, California Institute of Technology, Big Pine, 93513, CA, USA}

\author[0000-0003-2560-8023]{Nivedita Mahesh}
\affiliation{Cahill Center for Astronomy and Astrophysics, California Institute of Technology, Pasadena, 91125, CA, USA}
\affiliation{Owens Valley Radio Observatory, California Institute of Technology, Big Pine, 93513, CA, USA}

\author[0000-0003-2802-850X]{Brian O'Donnell}
\affiliation{Center for Solar-Terrestrial Research, New Jersey Institute of Technology, Newark, 07102, NJ, USA}

\author[0000-0001-6360-6972]{Kathryn Plant}
\affiliation{Owens Valley Radio Observatory, California Institute of Technology, Big Pine, 93513, CA, USA}
\affiliation{National Radio Astronomy Observatory, Socorro, 87801, NM, USA}

\author{Corey Posner}
\affiliation{Owens Valley Radio Observatory, California Institute of Technology, Big Pine, 93513, CA, USA}

\author{Travis Powell}
\affiliation{Owens Valley Radio Observatory, California Institute of Technology, Big Pine, 93513, CA, USA}

\author{Vinand Prayag}
\affiliation{Owens Valley Radio Observatory, California Institute of Technology, Big Pine, 93513, CA, USA}

\author{Andres Rizo}
\affiliation{Owens Valley Radio Observatory, California Institute of Technology, Big Pine, 93513, CA, USA}

\author[0000-0002-4992-4162]{Andrew Romero-Wolf}
\affiliation{Physical Insights LLC, Kaneohe, 96744, HI, USA}

\author[0000-0003-1647-7762]{Jun Shi}
\affiliation{Cahill Center for Astronomy and Astrophysics, California Institute of Technology, Pasadena, 91125, CA, USA}

\author[0000-0001-6495-7731]{Greg Taylor}
\affiliation{University of New Mexico, Albuquerque, 87131, NM, USA}

\author{Jordan Trim}
\affiliation{Owens Valley Radio Observatory, California Institute of Technology, Big Pine, 93513, CA, USA}

\author{Mike Virgin}
\affiliation{Owens Valley Radio Observatory, California Institute of Technology, Big Pine, 93513, CA, USA}

\author[0000-0002-6611-2668]{Akshatha Vydula}
\affiliation{School of Earth and Space Exploration, Arizona State University, Tempe, 85287, AZ, USA}

\author[0000-0002-9353-6204]{Sandy Weinreb}
\affiliation{Owens Valley Radio Observatory, California Institute of Technology, Big Pine, 93513, CA, USA}

\author[0000-0003-1734-2472]{David Woody}
\affiliation{Owens Valley Radio Observatory, California Institute of Technology, Big Pine, 93513, CA, USA}

\begin{abstract}
How the solar wind is heated to over a million degrees and accelerated to supersonic speeds remains an unresolved problem. 
One promising mechanism invokes numerous small-scale energy release events driven by interchange reconnection between open and closed magnetic field lines in the solar corona, yet direct evidence for their ubiquity and particle-acceleration nature has remained elusive.
Here, using sensitive radio imaging spectroscopy, we detect thousands of faint type III radio bursts, occurring at rates of approximately 500 per hour during otherwise quiescent periods. 
These bursts trace outward-propagating energetic-electron beams whose source regions lie near modeled open–closed magnetic boundaries.
Parker Solar Probe observations reveal energetic particles and enhanced electron plasma-wave activity in the near-Sun solar wind while the spacecraft is magnetically connected to one of the burst-producing regions.
Together, these observations support a scenario in which frequent, small-scale particle-acceleration events associated with interchange reconnection provide a pervasive channel for energetic-particle injection into the solar wind.
\end{abstract}


\section{Introduction}\label{sec1}

Solar wind is a continuous stream of high-speed flows of hot, million-degree plasma and energetic particles from the solar corona into the interplanetary space \cite{Cranmer2017}. The fast wind, usually described as having speeds of $>$400--500~km~s$^{-1}$ at 1 astronomical unit (au), is generally associated with coronal holes \cite{Krieger1973,Zirker1977}. On the other hand, the slow wind, which has lower speeds, often exhibits greater spatiotemporal variability, enrichment in elements with low first-ionization potential, and higher ionic charge states \cite{Schwadron1999, vonsteiger2000, Antiochos2011, Abbo2016}. While Eugene Parker first predicted the presence of a supersonic solar wind \cite{Parker1958}, which was soon confirmed by in situ measurements \cite{Gringauz1960,Neugebauer1962,Neugebauer1966}, the specific mechanisms responsible for driving the heating and acceleration of the solar wind remain unclear \cite{Cranmer2017,Verscharen2019,Viall2020, WangY2024}.

One leading mechanism proposed for the heating and acceleration of the solar wind is sustained magnetic reconnection between open and closed magnetic field lines, known as interchange reconnection. In fast wind regions, this process may occur between emerging magnetic polarities and the predominant open fields of the coronal hole \cite{Fisk1999,Bale2023}. In slow wind regions, the interchange reconnection may be present at or near the boundary between open and closed magnetic fields featuring a complex and highly dynamic network of separatrices and quasi-separatrix layers—collectively known as the separatrix web (S-web) \cite{Antiochos2011, Higginson2017}, which facilitates the release of plasma and energetic particles originally residing in closed coronal loops into the slow solar wind \cite{Fisk1996, Fisk1998, Schwadron1999, DelZanna2011, Bradshaw2011}. At the same time, energy released through these reconnection processes may heat the plasma and provide the momentum needed to accelerate the solar wind \cite{Viall2020, Chitta2023, Raouafi2023}. 

A major challenge in the interchange reconnection scenario is that large-scale reconnection events, such as those associated with flares and X-ray jets, occur too infrequently to supply the necessary momentum and energy to sustain the solar wind \cite{Savcheva2007,Cranmer2010}. Instead, an abundance of small-scale events---occurring many orders of magnitude more frequently than typical flares---is required. 
While high-resolution observations have identified possible thermal signatures of these prevalent nanoflare events \cite{Aschwanden2000, Chitta2023, Raouafi2023}, a critical question remains: do these small-scale events share the same fundamental physics as their macro-scale counterparts in accelerating particles to nonthermal energies, or are they purely thermal dissipative processes? If nanoflares indeed mirror large flares, they are expected to accelerate a fraction of source particles to nonthermal energies (see ref. \cite{Testa2014} for reports of possible indirect signatures inferred from their impact upon the transition region).
Thus, detecting energetic particles from prevalent interchange reconnection events has been considered a key line of evidence in supporting the interchange-reconnection scenario for solar-wind formation. However, since the emission signatures from nanoflare-accelerated particles are expected to be particularly weak, direct observational evidence has remained elusive. 

Type III radio bursts are one of the best-known solar radio burst types \cite{Wild1950,Reid2014}, produced by nonthermal electron beams propagating along open field lines at bulk speeds of around 0.1--0.5$c$, where $c$ is the speed of light (e.g., \cite{ChenB2013}). These bursts are closely associated with reconnection-driven events such as flares and jets and require open field lines for the accelerated electron beams to escape, making them excellent tracers of energy release in an interchange-reconnection geometry \cite{Krucker2011b}. In addition, the coherent nature of type III bursts makes them highly sensitive to even small populations of nonthermal electrons. This high sensitivity presents an opportunity to detect the nonthermal particle acceleration signatures produced by nanoflare-scale energy releases. 

Specifically, if a nanoflare-scale energy release occurs through interchange reconnection at an open–closed boundary, electrons accelerated to nonthermal energies may escape along the newly connected open flux. As they traverse the corona, they may trigger coherent plasma radiation at a frequency $\nu$ via bump-on-tail instabilities near the local electron plasma frequency $\nu_{\mathrm{pe}}$ or its second harmonic 
\begin{equation}
\nu = s\nu_{\mathrm{pe}} = s\,8980\sqrt{n_{\mathrm{e}}}\ {\rm Hz}, 
\end{equation}
where $s=1$ or 2 is the harmonic number and $n_{\mathrm{e}}$ is the local background electron density expressed in cm$^{-3}$. An electron beam propagating to the upper corona encounters a continuously decreasing ambient density, thereby producing radio emission at progressively lower frequencies; this manifests in a radio spectrogram as a characteristic type III burst with a negative frequency drift toward lower frequencies in time ($\mathrm{d}\nu/\mathrm{d}t < 0$).

However, nanoflare-associated type III radio bursts are expected to be orders of magnitude weaker than traditional flare-associated bursts, rendering them difficult to distinguish from the quiet-Sun background. Furthermore, their theoretically predicted high occurrence rate means these weak signatures frequently overlap in time and frequency, making the identification of individual events difficult without high sensitivity and temporal resolution. While the advent of new-generation radio arrays—such as the Murchison Widefield Array (MWA), the Low Frequency Array (LOFAR), and the Long Wavelength Array (LWA)—has led to the detection of numerous weak radio transients \cite{Tun2015, Mondal2020, Sharma2022}, identifying these as nanoflare-associated type III bursts and directly linking them to the solar wind source regions has remained an elusive challenge.

Here we report highly sensitive radio observations of the Sun in the 22--85 MHz meter-decameter wavelength range, made by the Long Wavelength Array at the Owens Valley Radio Observatory (OVRO-LWA; \cite{Anderson2018}) soon after the completion of its latest expansion in 2023. These observations are used to detect numerous type III radio bursts with flux densities as low as 0.01 sfu (solar flux unit, where $1\ \mathrm{sfu} = 10^4\ \mathrm{Jy}=10^{-19}\ \mathrm{erg}\ \mathrm{s}^{-1}\ \mathrm{cm}^{-2}\ \mathrm{Hz}^{-1}$), which amount to just about 1\% of the quiet Sun flux at these frequencies. In addition, the simultaneous imaging spectroscopy capability of OVRO-LWA allows us to localize the source regions of these faint type III radio bursts.
Combining these faint particle-acceleration signatures within global magnetohydrodynamics (MHD) modeling and concurrent in situ measurements made by the Parker Solar Probe (PSP) in the near-Sun solar wind at about 20 solar radii ($R_{\odot}$) provides cross-regime evidence supporting a scenario in which frequent small-scale particle-acceleration events near open--closed magnetic boundaries inject energetic particles onto open field lines and thereby feed the solar wind.
We first present the OVRO-LWA observations and analysis, followed by the MHD modeling results and PSP measurements, respectively. We then summarize and discuss the implications of the results.

\section{Results}\label{sec:results}

\subsection{OVRO-LWA Observations}\label{sec:res_lwa}

\begin{figure*}[ht!]
\centering
\includegraphics[width=.98\textwidth,height=.76\textheight,keepaspectratio]{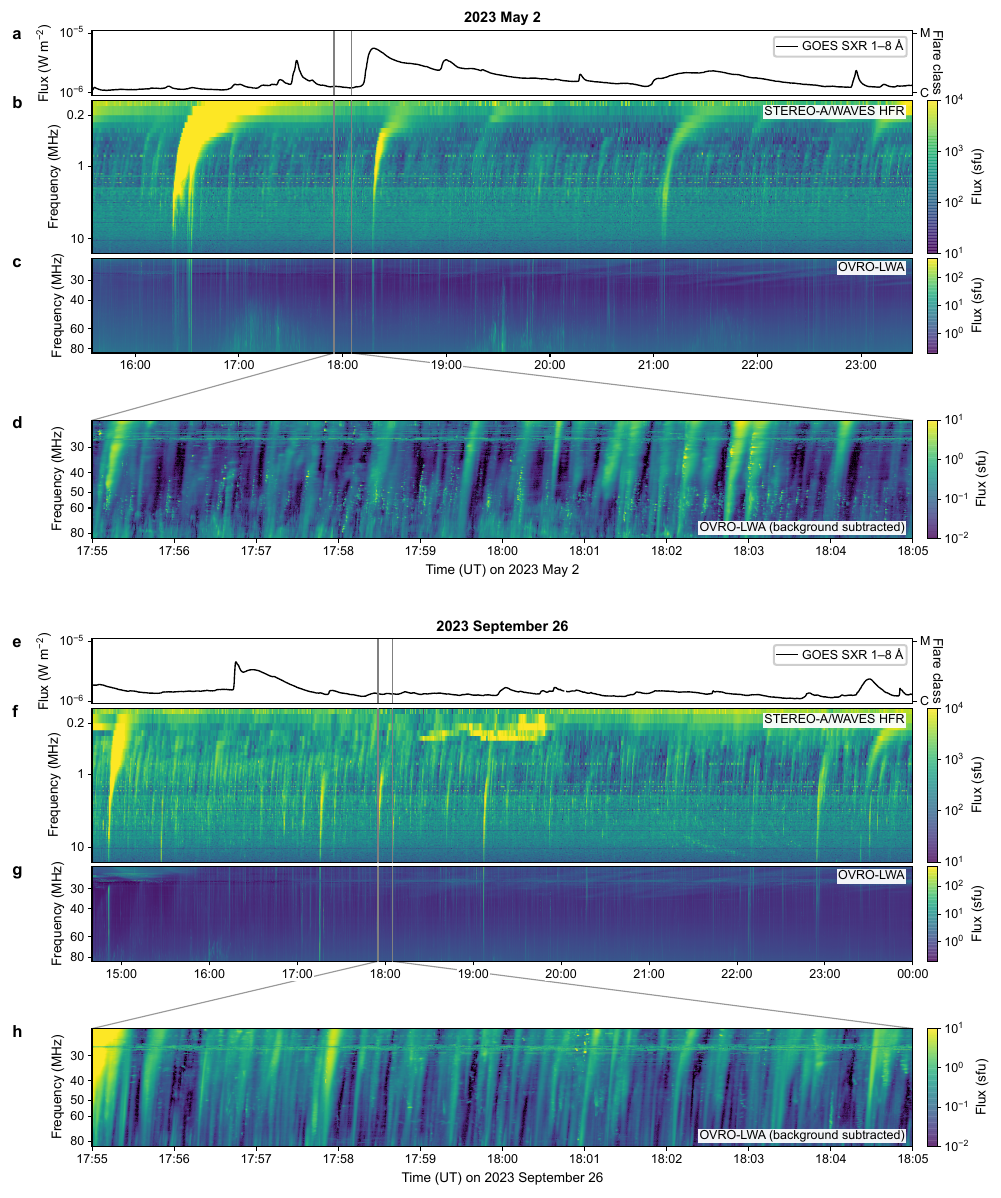}
\caption{\textbf{Weak type III radio bursts observed during seemingly calm days of solar activity on 2023 May 2 and 2023 September 26.} \textbf{a, e} Soft X-ray (SXR) 1--8 \AA\ flux observed by the Geostationary Operational Environmental Satellites (GOES). Radio dynamic spectrum over a broad frequency range of 125 kHz to 85 MHz obtained by STEREO-A/WAVES (\textbf{b, f}) and OVRO-LWA (\textbf{c, g}). \textbf{d, h} 10-minute example segments of background-subtracted OVRO-LWA radio dynamic spectrum during an X-ray quiescent period. Numerous weak type III radio bursts with flux values as low as 0.01 sfu. Such bursts are observed throughout the entire day. Source data are provided as a Source Data file.}\label{fig:type3_spec}
\end{figure*}

OVRO-LWA is a meter–decameter radio array capable of simultaneous full-Sun imaging spectroscopy and high-cadence beamformed dynamic spectroscopy over 13.4–86.9 MHz. Its high sensitivity following the 2023 expansion enables the detection and localization of radio bursts far weaker than those accessible to previous instruments. Details of the array configuration, observing modes, calibration, and imaging procedures are provided in Methods, subsection ``OVRO-LWA Observations and Data Analysis.''

\begin{figure*}[ht!]
\centering
\includegraphics[width=.70\textwidth,height=.70\textheight,keepaspectratio]{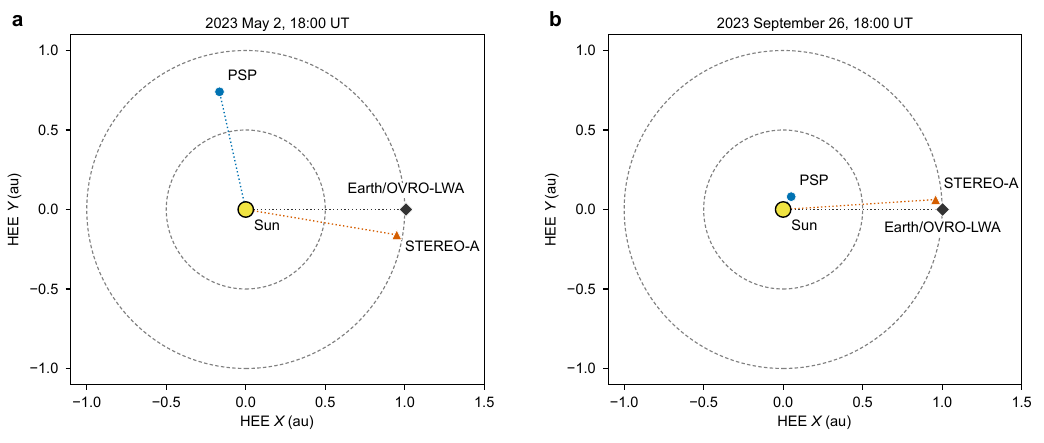}
\caption{\textbf{Locations of Earth, STEREO-A, and PSP spacecraft during the two observing periods.} \textbf{a, b} Earth (OVRO-LWA) and spacecraft locations projected onto the Heliocentric Earth Ecliptic (HEE) coordinate system for 2023 May 2 and 2023 September 26, respectively. The Sun is at the origin, and the positive $X$ axis points toward Earth. Grey dashed circles indicate heliocentric distances of 0.5 and 1 astronomical unit (au).}\label{fig:sc_loc}
\end{figure*}

Figure~\ref{fig:type3_spec} shows full-day composite radio dynamic spectra of the Sun on 2023 May 2 and 2023 September 26, made by combining the dynamic spectral data obtained by OVRO-LWA's beamforming mode and the WAVES radio and plasma-wave instrument onboard the Solar TErrestrial RElations Observatory's Ahead (STEREO-A) spacecraft \cite{Bougeret2008}. On both days, solar activity was at a relatively low level, with only several C-class flares present in the soft X-ray (SXR) flux recorded by the near-Earth Geostationary Operational Environmental Satellite (GOES) (Figures~\ref{fig:type3_spec}(a) and (e)). STEREO-A, which was located very close to the Earth at the time (Figure~\ref{fig:sc_loc}), observed a storm of hectometric-kilometric type III radio bursts from 0.1--16~MHz (Figures~\ref{fig:type3_spec}(b) and (f)). At these wavelengths, the bursts are usually referred to as interplanetary type III bursts, whose low emission frequencies correspond to plasma densities characteristic of the solar wind and interplanetary medium that the type-III-burst-emitting electron beams traverse \cite{Reid2014}. The occurrence rate of the interplanetary type III radio bursts during the storm is approximately ten per hour, consistent with earlier reports at this frequency range \cite{Fainberg1970, Eastwood2010, Cattell2021, Harra2021}. After compensating for the light-travel time difference, one may find a counterpart in the OVRO-LWA dynamic spectrum for nearly every interplanetary type III radio burst observed by STEREO-A/WAVES, suggesting their common origin. More interestingly, with a high sensitivity, OVRO-LWA observed orders of magnitude more type III radio bursts even during seemingly quiescent times. Figures~\ref{fig:type3_spec}(d) and (h) show 10-minute example segments of background-subtracted OVRO-LWA radio dynamic spectra during X-ray quiescent periods, which show numerous type III radio bursts with flux as weak as 0.01 sfu. All the observed type III radio bursts have negative frequency drift ($\mathrm{d}\nu/\mathrm{d}t < 0$) extending to the highest-frequency end of our frequency window (87~MHz), suggesting that they are associated with upward-propagating electron beams. Such bursts persist throughout the entire day.

Using a peak-finding algorithm (see Methods, subsection ``OVRO-LWA Observations and Data Analysis''), we have identified a total of 4452 and 5177 type III bursts in 45--55 MHz for 2023 May 2 and 2023 September 26 with 8 and 10 hours of observations, respectively. The burst occurrence rate for both days exceeds a sustained average value of 500 bursts per hour. If we include the more frequent and relatively narrower-band bursts at high frequencies seen on 2023 May 2, the rate is about 2 times higher. 
Using the recorded flux of each identified burst $S$ (as the net increase of the peak flux against the background), we can construct the differential flux distribution function $f(S)=\mathrm{d}N/\mathrm{d}S$ of the bursts, defined as the number of bursts $N$ per unit flux (see Methods, subsection ``OVRO-LWA Observations and Data Analysis''). 

\begin{figure*}[ht!]
\centering
\includegraphics[width=.70\textwidth,height=.70\textheight,keepaspectratio]{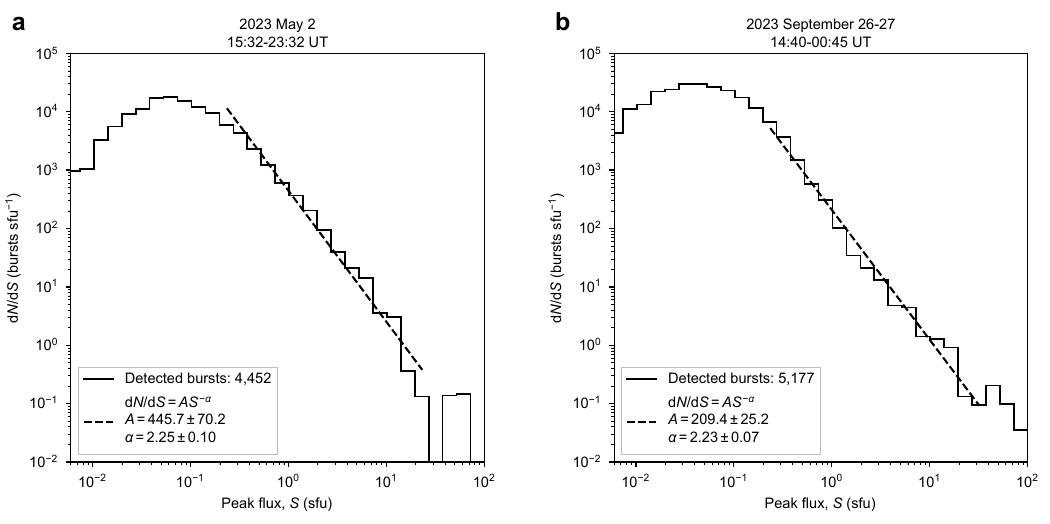}
\caption{\textbf{Differential flux distributions of type III radio bursts observed by OVRO-LWA.} \textbf{a} 2023 May 2, 15:32–23:32 UT, with 4452 detected bursts. \textbf{b} 2023 September 26, 14:40 UT, to September 27, 00:45 UT, with 5,177 detected bursts. $S$ is the maximum background-subtracted 45--55 MHz flux of each burst. Solid stepped curves show the number of bursts $N$ in logarithmic flux bins divided by the corresponding linear bin widths. Dashed curves show the power-law fits following Equation~\ref{eq:powerlaw} over $0.2 < S < 40$ sfu; $A$ is the normalization and $\alpha$ the power-law index. Source data are provided as a Source Data file.}\label{fig:type3_dist}
\end{figure*}

The differential peak-flux occurrence distribution is fit with a power-law function in 0.2--40 sfu
\begin{equation}
f(S)=AS^{-\alpha},
\label{eq:powerlaw}\end{equation}
where $A$ is the normalization and $\alpha$ is the power-law index. The best-fit power-law indices are \(\alpha=2.25\pm0.10\) and \(2.23\pm0.07\) for 2023 May 2 and 2023 September 26, respectively (Figure~\ref{fig:type3_dist}). The two values are statistically indistinguishable. These indices characterize the occurrence distribution of observed burst peak fluxes, rather than the radio-frequency spectrum of an individual burst or the energy spectrum of the emitting electrons. They therefore cannot be compared directly with radio-frequency spectral indices such as those calculated for incoherent synchrotron emission (e.g., \cite{Falla1999}). Our indices are moderately steeper than those of the differential distributions of regular type III bursts at shorter metric wavelengths ($\alpha=1.66$--1.80) \cite{Saint-Hilaire2013}, but are comparable to the distributions of type III burst storms at longer, decametric--hectometric wavelengths ($\alpha=2.10$--2.36) \cite{Eastwood2010}. At still lower frequencies, Morioka et al.~\cite{Morioka2007} reported a substantially steeper weak-burst branch, for which the occurrence counts in logarithmic intensity bins scale approximately as \(S^{-3.61}\)--\(S^{-3.68}\). Because those counts were not normalized by the corresponding linear flux-bin widths, the reported indices are not directly equivalent to \(\mathrm{d}N/\mathrm{d}S\); assuming equally spaced logarithmic bins, they correspond approximately to differential indices of \(\alpha=4.61\)--\(4.68\).

\begin{figure*}[ht!]
\centering
\includegraphics[width=.98\textwidth,height=.70\textheight,keepaspectratio]{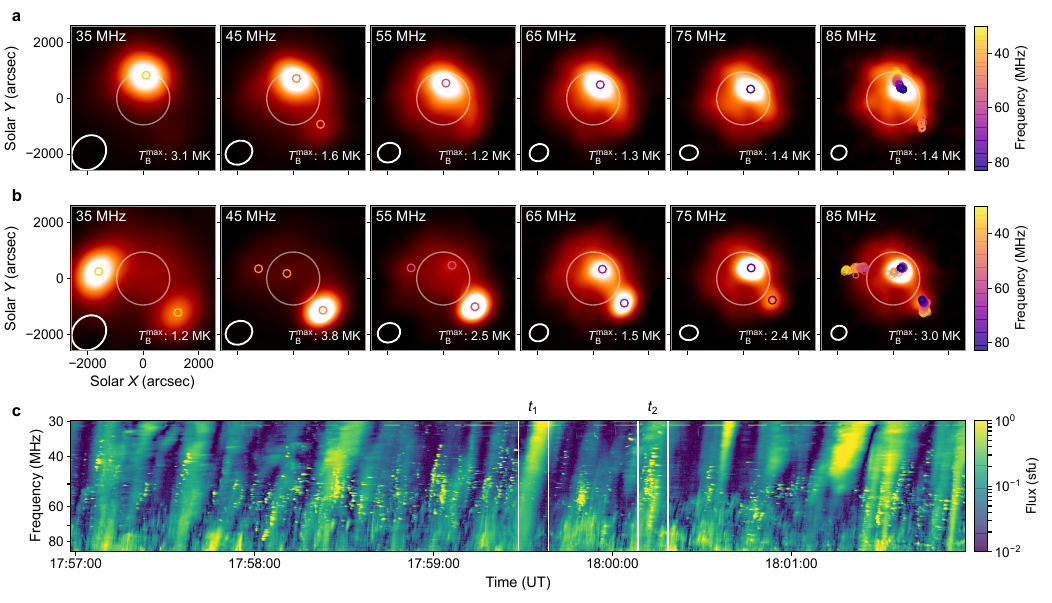}
\vspace{-0.1in}
\caption{\textbf{OVRO-LWA imaging spectroscopy of weak type III radio bursts.} \textbf{a, b} Full-disk OVRO-LWA radio images at six selected frequencies during 10 s integrations on 2023 May 2, 17:59:28-17:59:38 and 18:00:08-18:00:18 UT, respectively. Colored open circles mark the detected burst centroids. The rightmost panels aggregate centroids across frequencies, with dark purple to yellow indicating decreasing frequencies as shown in the color bar on the right. $T_{\mathrm{B}}^{\rm max}$ gives the peak brightness temperature in megakelvin (MK). The central white circle outlines the optical solar limb. White ellipses at the lower left show the synthesized beam at the corresponding frequency. \textbf{c} Background-subtracted OVRO-LWA radio dynamic spectrum obtained with its beamforming mode. The white boxes labeled $t_1$ and $t_2$ mark the two imaging intervals in the upper panels. An animation from 17:40 to 18:10 UT is available as Supplementary Movie~\ref{movie:type3_imaging}.}\label{fig:type3_imaging}
\end{figure*}

For context, typical hectometric--kilometric type III burst storms have reported occurrence rates of order 10 bursts per hour  \cite{Fainberg1970, Eastwood2010, Cattell2021, Harra2021}. The micro-type III bursts reported near 1 MHz by ref. \cite{Morioka2007} reached short-term rates of approximately 50--200 bursts hr\(^{-1}\) during selected active intervals, whereas the population detected here maintains a rate of 500 bursts per hour throughout the full 8--10 hr observing periods. Absolute occurrence rates are not directly comparable across these studies because of differences in observing frequency, instrumental sensitivity, and event-selection procedures. Nevertheless, the higher rate found here likely reflects, at least in part, OVRO-LWA's sensitivity to faint bursts. 
The detected burst rate is also more than two orders of magnitude higher than reported X-ray microflare rates of a few events per hour with energies $\gtrsim\!10^{27}$ erg per event \cite{Crosby1993, Hannah2008}. It is more comparable to the reported rates of ultraviolet (UV) or extreme ultraviolet (EUV) transients and jetlets in the nanoflare energy regime ($10^{24}$–$10^{25}$ erg per event), which occur at rates of $10^3$–$10^4$ events per hour \cite{Aschwanden2000, Parnell2000, Raouafi2023}. The high occurrence rate suggests that these faint type III radio bursts may represent the nonthermal counterpart of nanoflare-like energy release events in the solar corona. We refer to this faint, highly frequent burst population phenomenologically as nano-type III radio bursts hereafter. 
We note that some nanoflare models assume substantially higher occurrence rates. For example, ref. \cite{Chhabra2021} adopted an overall rate of $1.8\times10^6$ events per hour over their modeled range of coronal loop lengths. The bursts detected here may therefore represent only the subset of nanoflares that accelerate electrons onto open field lines and produce type III bursts within our observing band and sensitivity limit.

The simultaneous imaging capabilities of OVRO-LWA, combined with its high sensitivity and dynamic range, allow us to localize the source regions of these weak bursts. 
Figure~\ref{fig:type3_imaging} presents radio spectral imaging results for two representative 10-s integrations on 2023 May 2. Each imaging interval captures multiple faint type III bursts with distinct temporal and spectral characteristics, as revealed by high-resolution spectrograms. 
In the first example (panel (a)), a dominant broadband type III burst originates from a source in the northwest quadrant of the solar disk. 
The second 10-s period is more complex, with at least three distinct source regions contributing to overlapping type III burst features in the dynamic spectrum. In addition to a disk source, two other sources are detected above the eastern and southwestern limbs. The southwestern limb source appears brighter and patchy in the spectrogram (sometimes referred to as a type III-b burst \cite{deLaNoe1972}),  while the eastern limb source produces relatively smooth emission against the background. 

The burst centroids, shown as small color circles in Figure~\ref{fig:type3_imaging}, exhibit a systematic northward drift toward lower frequencies, reflecting the upward propagation of the electron beam through a progressively lower-density coronal environment (e.g., \cite{ChenB2013,Mann2018}). This density gradient results in plasma radiation at decreasing radio frequencies, consistent with the negative frequency drift observed in the dynamic spectrum.
Both limb sources display a frequency-dependent centroid shift, with lower-frequency centroids positioned farther from the solar limb, indicating emission from greater coronal heights. The presence of spatially distinct bursts with overlapping spectral-temporal signatures suggests that the occurrence frequency we derive from the dynamic spectrum is likely a lower limit.

\begin{figure*}[ht!]
\centering
\includegraphics[width=.98\textwidth,height=.70\textheight,keepaspectratio]{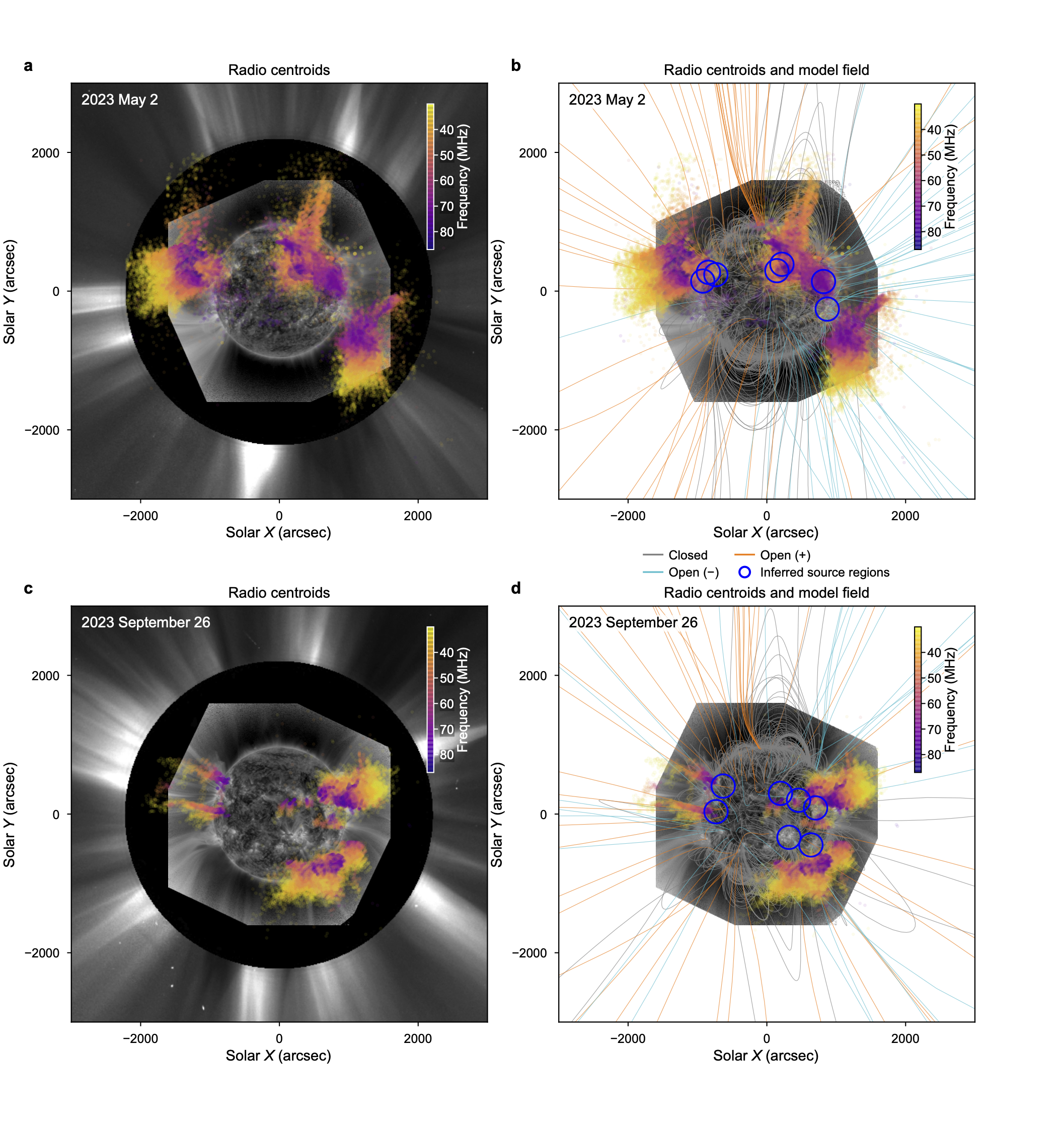}
\vspace{-0.3in}
\caption{\textbf{Distribution of nano-type III radio burst centroids.} \textbf{a} Distribution of nano-type III radio burst centroids observed on 2023 May 2 from 16:26 UT to 23:14 UT. Dark purple to yellow denotes decreasing burst frequencies, which trace electron beams injected into the upper corona. The background is a composite of a 171 \AA\ EUV image from the Solar Ultraviolet Imager (SUVI) on Geostationary Operational Environmental Satellite 16 (GOES-16; inner) and a white-light image from the Large Angle and Spectrometric Coronagraph (LASCO) C2 on the Solar and Heliospheric Observatory (SOHO; outer). \textbf{b} The same radio centroids overlaid on the SUVI image and magnetic field lines derived from the three-dimensional global MHD model. Gray lines are closed field lines. Orange and cyan lines denote open field lines with positive and negative magnetic polarities, respectively.  Blue circles indicate broad, inferred low-coronal source regions toward which the high-frequency ends of the type III burst trajectories converge. These regions are shown in relation to nearby active regions and the large-scale modeled open--closed magnetic topology. \textbf{c, d} Similar to (a, b), respectively, but for 2023 September 26. The nano-type III radio burst centroids shown are from 16:00 UT to 23:00 UT. Source data are provided as a Source Data file.}\label{fig:type3_cents_2days}
\end{figure*}

Figures~\ref{fig:type3_cents_2days}(a) and (c) show the spatial distribution of all the nano-type III burst centroids observed on 2023 May 2 and 2023 September 26, respectively.
The burst centroids appear to cluster around several main source regions, with their low-frequency ends fanning out toward higher coronal heights. In each cluster of the nano-type III source regions, the high-frequency ends of the source centroids converge toward a distinct active region group on the disk (blue circles in Figures~\ref{fig:type3_cents_2days}(b) and (d)). 
Such convergence at high frequencies suggests that the electron beams originate in the low corona. Because the majority of the observed bursts extend to the upper edge of the OVRO-LWA observing band (87 MHz), the highest-frequency centroids represent only the lowest directly observed portions of the beam trajectories, rather than the electron acceleration sites themselves. The latter are expected to occur at greater plasma densities and therefore at lower coronal heights. For fundamental plasma emission, the upper observing frequency corresponds to an electron density $n_{\mathrm{e}}$ of about $0.9\times10^8$~cm$^{-3}$; comparison with coronal density models suggests that the electron acceleration regions lie broadly below a heliocentric distance of 1.2--1.3~$R_{\odot}$, although their precise locations cannot be determined from the available frequency coverage (see Methods, subsection ``OVRO-LWA Observations and Data Analysis''). The inferred coronal heights of the highest frequency sources are broadly consistent with the observed centroid locations of off-limb source centroids in Figure~\ref{fig:type3_cents_2days}. We caution that radio propagation effects such as scattering by coronal inhomogeneities or turbulence can lead to angular broadening and displacement of the apparent centroid locations of the type III burst sources \cite{Bastian1994,Kontar2017b}. However, these effects mainly bias the apparent radial positions of the radio sources toward greater heights, while having limited impact on their relative placement with respect to large-scale coronal structures. Thus, the apparent heights of the off-limb radio source centroids may be regarded as an upper limit, consistent with the estimate based on coronal density models.

\subsection{3D MHD Modeling}\label{sec:res_mhd}

To place the source regions of the observed nano-type III radio bursts into a broader context, we utilize a global, three-dimensional (3D) MHD simulation of the solar corona. The 3D MHD models used in this study are produced with the Magnetohydrodynamic Algorithm outside a Sphere (MAS) model \cite{Mikic1999} to construct the 3D global magnetic field for the two periods of interest. The model solves the resistive MHD equations on a global, non-uniform spherical grid extending from 1 to 30 $R_{\odot}$. Additionally, MAS incorporates non-ideal energy transport processes relevant to low-coronal dynamics, such as coronal heating, radiative losses, and electron heat conduction.

\begin{figure*}[ht!]
\centering
\includegraphics[width=.98\textwidth,height=.70\textheight,keepaspectratio]{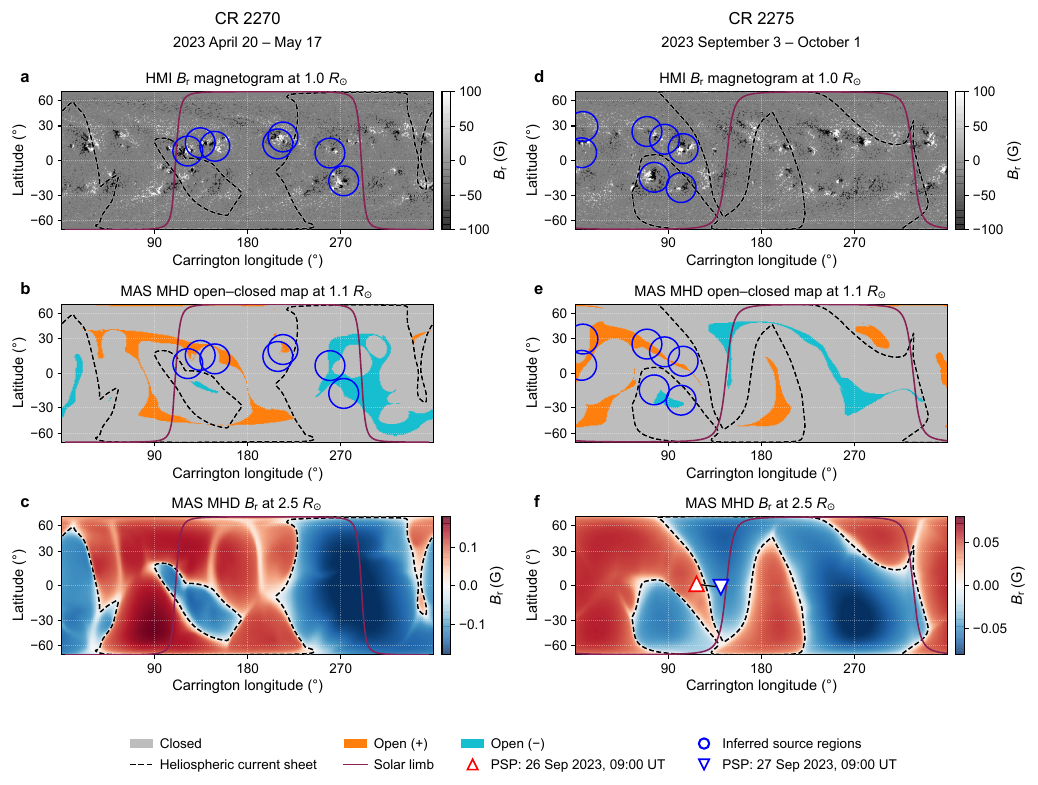}
\caption{\textbf{Magnetic field connectivity derived from the three-dimensional global MHD model for Carrington Rotations (CRs) 2270 and 2275.} \textbf{a} Surface radial magnetic field observed by the Helioseismic and Magnetic Imager (HMI) on the Solar Dynamics Observatory (SDO) for Carrington Rotation 2270 (from 2023 April 20 to May 17). The black dashed curves mark the projected heliospheric current sheet (HCS). Dark magenta curves in the left and right columns denote the Earth-view solar limb on 2023 May 2 and September 26, respectively. \textbf{b} Open-closed field map evaluated at a reference heliocentric distance of 1.1 $R_{\odot}$ using the 3D MHD model. Orange and cyan areas indicate open field regions with positive and negative polarities, respectively; gray areas denote closed field regions. \textbf{c} Radial magnetic field map at 2.5$R_{\odot}$ derived from the 3D MHD model. The HCS is defined by the magnetic polarity inversion line at this height. \textbf{d--f} Same as (a)--(c), but for CR 2275 (from 2023 September 3 to October 1). In (f), the red upward-pointing and blue downward-pointing triangles mark the Parker Solar Probe (PSP) footpoints ballistically mapped to 2.5 solar radii at 09:00 UT on 2023 September 26 and 27, respectively, assuming a solar-wind speed of 300 km s$^{-1}$; the black curve connects the intervening mapped positions during the HCS-crossing period shown in Figure~\ref{fig:psp_in_situ}. Blue circles in (a, b, d, e) indicate the broad source regions of the type III radio bursts defined by the convergence of the high-frequency burst trajectories (see Figure~\ref{fig:type3_cents_2days}).
}\label{fig:mhd}
\end{figure*}

The primary inputs to the MAS model include the magnetic boundary conditions at the solar surface and the coronal heating model. The magnetic boundary conditions are derived from the full-Sun synoptic map for Carrington Rotations (CR) 2270 and 2275, which represents radial magnetic fields observed at the solar surface based on magnetograms collected by the Helioseismic and Magnetic Imager (HMI \cite{Scherrer2012}) onboard the Solar Dynamics Observatory (SDO) from 2023 April 20 to 2023 May 17 and 2023 September 3 to 2023 October 1, respectively (Figures~\ref{fig:mhd}(a) and (d)). The resulting maps are then scaled and re-gridded using a flux-conserving algorithm to align with the MAS computational mesh, which has grid sizes of $255 \times 143 \times 300$ for the radial ($r$), co-latitudinal ($\theta$), and longitudinal ($\phi$) dimensions. For the coronal heating model, we adopt a methodology similar to that described in refs. \cite{Lionello2009,Yang2024}.

In this study, the MAS models provide 3D volume-filling representations of the magnetic field and plasma state, capturing the balance between magnetic and hydrodynamic forces. We note that this synoptic MHD model provides a time-independent, steady-state solution driven by Carrington magnetograms. Consequently, it cannot dynamically simulate individual, transient energy releases or predict the precise timing of localized events. Instead, the model serves as a global structural skeleton to characterize the large-scale magnetic connectivity surrounding the broadly inferred radio source regions.

\begin{figure*}[ht!]
\centering
\renewcommand{\figurename}{Supplementary Figure}
\renewcommand{\theHfigure}{supp.2}
\figurenum{2}
\includegraphics[width=.98\textwidth,height=.68\textheight,keepaspectratio]{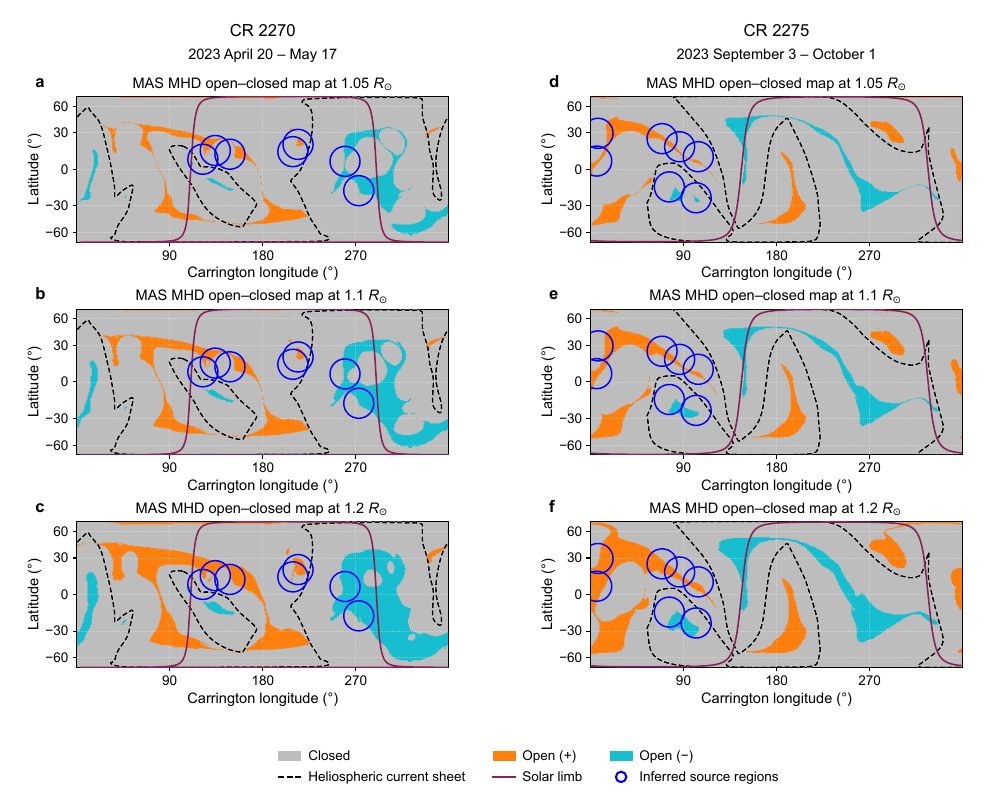}
\vspace{-0.2in}
\caption{\textbf{Open-closed field maps traced from different reference heights.} Maps are calculated using the Magnetohydrodynamic Algorithm outside a Sphere (MAS) three-dimensional magnetohydrodynamic (MHD) model. Similar to Fig.~6(b) and (e) of the main article, orange and cyan areas indicate open field regions with positive and negative polarities, respectively. Gray areas denote closed field regions.  Blue circles indicate the broad source regions of the type III radio bursts defined by the convergence of the high-frequency type III burst trajectories. The black dashed curve is the projected heliospheric current sheet (HCS) derived from the radial magnetic field $B_{\mathrm{r}}$ map at 2.5~solar radii ($R_{\odot}$). Rows from top to bottom show the open--closed field maps traced from three different reference heliocentric distances $r$ of $r/R_{\odot}=1.05$, 1.1, and 1.2. \textbf{a}--\textbf{c} and \textbf{d}--\textbf{f} are maps for Carrington rotation (CR) 2270 and CR 2275, respectively. The dark magenta curves in the left and right columns denote the Earth-view solar limb on 2023 May 2 and 2023 September 26, respectively.}\label{extfig:height_sensitivity}
\end{figure*}

Selected field lines from the 3D MHD models are shown in Figures~\ref{fig:type3_cents_2days}(b) and (d) for CR 2270 and 2275, covering the two observing periods of 2023 May 2 and 2023 September 26, respectively. 
To determine the magnetic connectivity, seed points are placed at $1^{\circ}$ intervals in Carrington longitude and latitude on a spherical sampling surface at $1.1\,R_{\odot}$. From each seed point, the magnetic field line is traced in both directions through the full 3D MAS domain until each branch reaches either the inner boundary at $1\,R_{\odot}$ or the outer boundary at $30\,R_{\odot}$. A field line is classified as open within the model if one branch reaches the outer boundary and as closed if both branches return to the inner boundary. Thus, a field line that intersects the sampling surface but closes at a greater height remains classified as closed; the sampling surface does not cap the tracing. 
The $1.1\,R_{\odot}$ surface is adopted as a representative low-coronal sampling surface rather than as an inferred height of the individual reconnection events. It lies below the approximate 1.2--1.3$\,R_{\odot}$ upper bound inferred from the radio observations. At this height, much of the fine-scale topology associated with the lowest-lying coronal loops is suppressed, while larger closed structures and their interfaces with open flux remain represented. 
We tested the sensitivity of the connectivity maps to the choice of sampling height by repeating the field-line classification at $r/R_{\odot}=1.05$, 1.1, and 1.2. Although the detailed shapes of the open--closed boundaries vary with height (Supplementary Fig.~\ref{extfig:height_sensitivity}), the large-scale open--closed interfaces persist throughout the tested range.

In Figures~\ref{fig:mhd}(b) and (e), we show the open--closed connectivity maps evaluated on the $1.1\,R_{\odot}$ sampling surface for CR 2270 and CR 2275, respectively. 
Within the observational and modeling limitations discussed above, the broad low-coronal regions inferred from the high-frequency end of the type III radio burst trajectories lie close to active-region magnetic structures adjacent to modeled open--closed boundaries.
These modeled open--closed field boundaries form part of the complex network of magnetic separatrices known as the S-web, which may provide pathways for particles and energy released near such interfaces to access open flux and ultimately enter the solar wind \cite{Antiochos2011,baker2023}.

\subsection{Parker Solar Probe Observations}\label{sec:res_in_situ}

\begin{figure*}[ht!]
\centering
\includegraphics[width=.98\textwidth,height=.70\textheight,keepaspectratio]{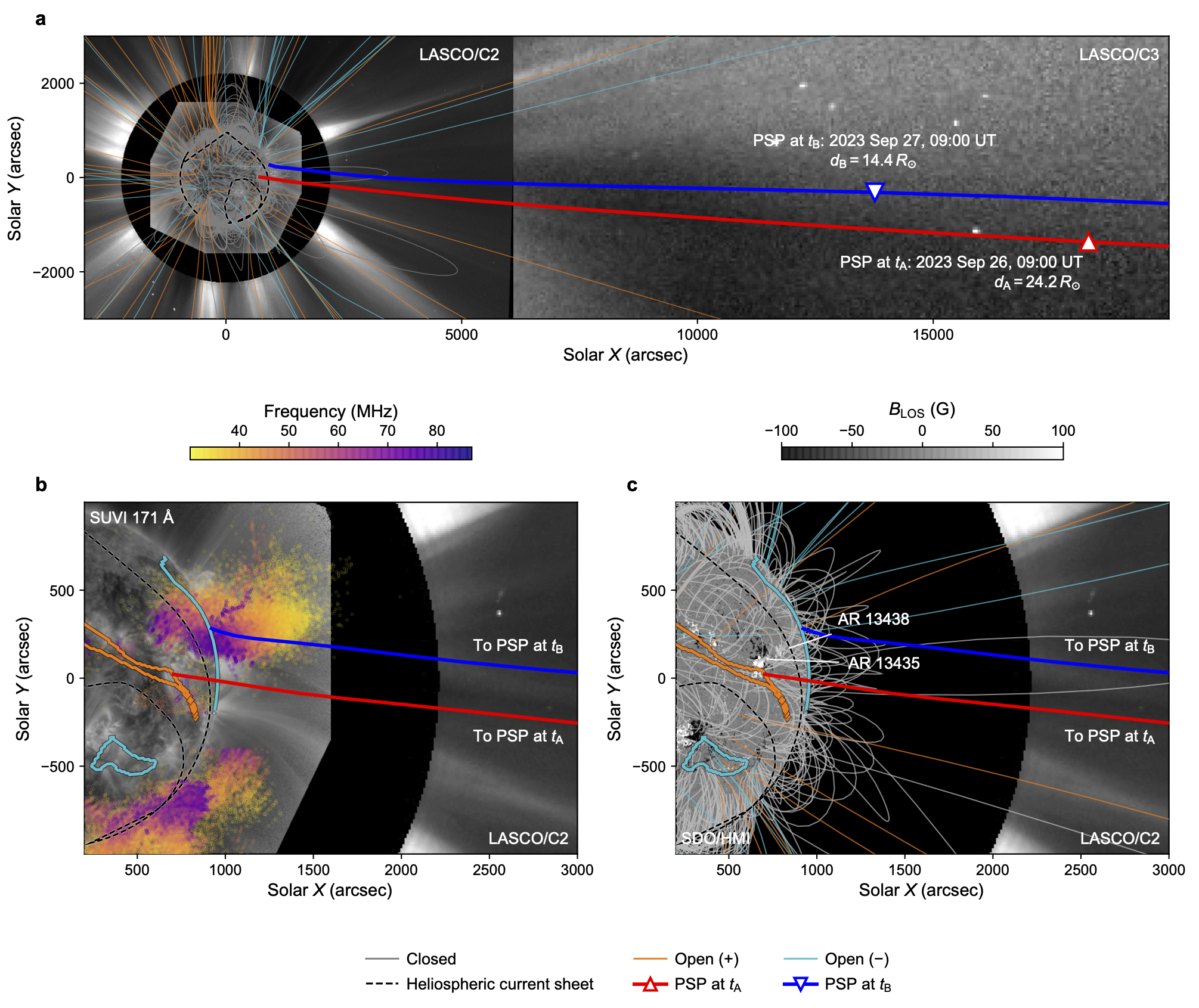}
\caption{{\textbf{PSP crossed a nano-type-III-radio-burst source region during its seventeenth perihelion.} \textbf{a} Red upward-pointing and blue downward-pointing triangles show the locations of the PSP spacecraft at 09:00 UT on 2023-09-26 ($t_{\mathrm{A}}$) and 2023-09-27 ($t_{\mathrm{B}}$), respectively. Thick red and blue curves denote model magnetic field lines connected to PSP at these times. The background combines GOES-16/SUVI 171 \AA\ image (inner) and SOHO/LASCO C2 and C3 white light coronagraph images (outer). Thin orange, cyan, and gray curves are positive-polarity open, negative-polarity open, and closed magnetic field lines, respectively, derived from the 3D MHD model. The black dashed curves show the HCS derived at 2.5~$R_{\odot}$ projected near the solar surface. \textbf{b} Enlarged view of the region traversed by the modeled PSP footpoints during the HCS crossing. Orange and cyan contours outline open field regions with positive and negative polarities, respectively. Colored circles show the type III radio burst centroids observed on 2023 September 26 from 16:00 to 23:00 UT, as in Figure~\ref{fig:type3_cents_2days}(c). Colors indicate frequency, from yellow at lower frequencies to dark purple at higher frequencies.  \textbf{c} As in (b), but with the photospheric line-of-sight magnetogram observed by SDO/HMI together with model field lines. White and black regions in the magnetogram correspond to positive and negative polarity, respectively. AR labels identify active regions. Source data are provided as a Source Data file.}}\label{fig:psp_crossing}
\end{figure*}

To investigate whether this remote-sensing and modeled-topology association has a near-Sun interplanetary space counterpart, we examine direct in situ measurements made by PSP during its 17th perihelion period from 2023 September 26 to 28. 
When the spacecraft was rapidly approaching the Sun, it crossed an open-closed magnetic field boundary from 2023 September 26 at approximately 09 Universal Time (UT) to 2023 September 27 at about 09 UT at a heliocentric distance of 14.4--24.2~$R_{\odot}$ (red and blue triangles in Figure~\ref{fig:psp_crossing}(a)). This crossing period, when mapped to near the solar surface using our 3D global MHD modeling results, coincides with the passage of an active nano-type-III-burst source region near the west solar limb (Figure~\ref{fig:psp_crossing}(b)), allowing us to investigate the associated in situ magnetic field and energetic particle signatures. No analogous in situ comparison is available for 2023 May 2 because PSP was located at a large distance ($0.76$~au; see Figure~\ref{fig:sc_loc}).

\begin{figure*}[ht!]
\centering
\includegraphics[width=.98\textwidth,height=.72\textheight,keepaspectratio]{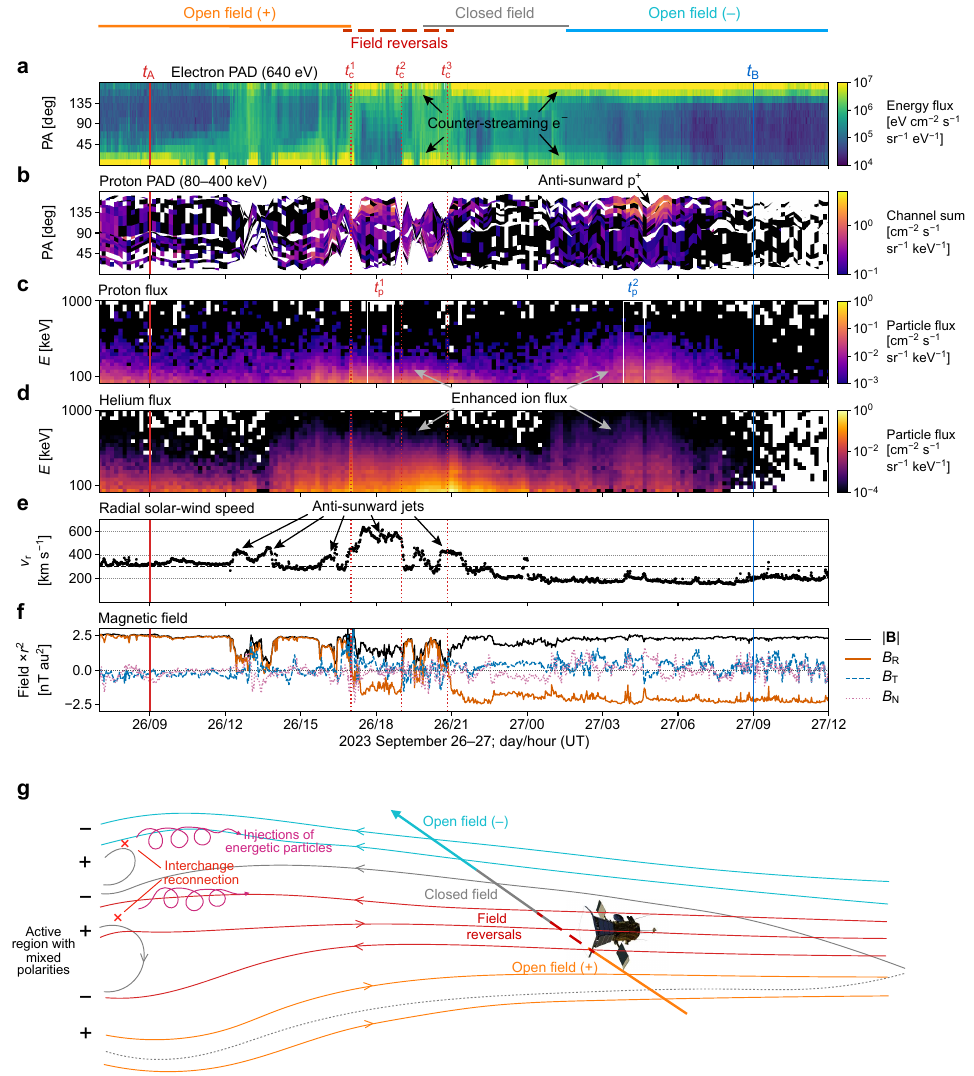}
\caption{{\textbf{PSP in situ measurements as it crossed a nano-type-III-burst source region on 2023 September 26--27.} \textbf{a} Pitch-angle distribution (PAD) of 640 eV electrons. Pitch angles are measured relative to the local magnetic-field direction; 0$^{\circ}$ and 180$^{\circ}$ indicate parallel and antiparallel propagation, respectively. \textbf{b} Proton PAD, shown as the sum of differential particle fluxes within 80--400~keV. 
\textbf{c, d} Differential proton and helium particle fluxes, respectively, averaged over available look directions.
\textbf{e} Radial solar-wind velocity $v_{\mathrm{r}}$. \textbf{f} Magnetic-field amplitude $|\mathbf{B}|$ (black solid) and radial, tangential, and normal (RTN) components $B_{\mathrm{R}}$ (vermillion solid), $B_{\mathrm{T}}$ (blue dashed), and $B_{\mathrm{N}}$ (purple dotted) in the Sun-centered RTN coordinate system. Particle fluxes and field values are multiplied by $(r/1\,\mathrm{au})^2$, where $r$ is heliocentric distance in au. Dotted red lines mark polarity reversals $t_{\mathrm{c}}^{1,2,3}$ at 17:00, 19:00, and 20:50 UT on September 26. White boxes $t_{\mathrm{p}}^{1,2}$ mark September 26, 17:40--18:40 UT and September 27, 03:50--04:40 UT. Solid red and blue vertical lines mark $t_{\mathrm{A}}$ and $t_{\mathrm{B}}$ at 09:00 UT on September 26 and 27, respectively, as in Figure~\ref{fig:psp_crossing}. \textbf{g} Schematic sketch of PSP's trajectory when it traversed the near-Sun solar wind featuring a large-scale HCS near an open-closed field boundary, in correspondence with the observed in situ signatures. The thick orange, red dashed, gray, and cyan trajectory segments represent positive-polarity open field region, field reversals, closed field, and a negative-polarity open field. Representative field lines are shown as thin curved lines (dotted black line denotes the closed field not encountered by the spacecraft). Energetic particles are injected from the low corona due to interchange reconnection. Red crosses mark reconnection sites, magenta curves and arrows represent energetic-particle injections, and plus and minus signs indicate photospheric magnetic polarity. Source data are provided as a Source Data file.}}\label{fig:psp_in_situ}
\end{figure*}

Over this 24-hr period, the bulk solar wind speeds measured by PSP generally stay between 200--300~km~s$^{-1}$, with brief periods of high-speed ($>$400~km~s$^{-1}$) bursty outflows (Figure~\ref{fig:psp_in_situ}(e)). At such close distances, the solar wind is still accelerating \cite{Dakeyo2022,Halekas2023}. As a result, fast solar wind with an eventual speed of greater than the typical threshold speed of 400--500~km~s$^{-1}$ at 1 au may appear substantially slower. Statistical and modeling studies of solar wind speeds at both large and close distances suggest that a lower threshold of about 330--360~km~s$^{-1}$ at 20~$R_{\odot}$ may be used \cite{Dakeyo2022,Ervin2024}. The wind speeds during our period of interest generally fall into the slow wind regime, although without additional measurements of, e.g., the suprathermal ion charge states and Alfv\'{e}nicity, the specific type of the solar wind the spacecraft traversed can not be conclusively determined.

During this period, the in situ radial magnetic field component $B_{\rm R}$, measured by the FIELDS instrument suite \cite{Bale2016} onboard PSP, flips its sign from its initial positive polarity to negative polarity (red-orange curve in Figure~\ref{fig:psp_in_situ}(f)), indicating that it has crossed a large-scale heliospheric current sheet (HCS). The HCS is also revealed in the global MHD model. When projected onto the solar surface (dashed black line in Figure~\ref{fig:psp_crossing}(a)), one section of the HCS lies near the west solar limb, with its orientation generally in the north-south direction between two open field regions with opposite polarities (Figures~\ref{fig:psp_crossing}(b) and (c)). At the base of this HCS section, closed field lines dominate, corresponding to coronal loops and streamers seen in the 171 \AA\ EUV image observed by the Solar Ultraviolet Imager (SUVI) onboard the GOES-16 satellite \cite{Darnel2022}, and the white-light image obtained by the Large Angle and Spectrometric Coronagraph (LASCO) onboard the Solar and Heliospheric Observatory (SOHO) \cite{Brueckner1995} (Figure~\ref{fig:psp_crossing}(a)). An active region (AR) group, consisting of ARs 13435 and 13438, is seen near the open-closed field boundary (Figure~\ref{fig:psp_crossing}(c)). This HCS crossing has three closely spaced magnetic field polarity reversals on 2023 September 26 from 17 UT to 21 UT (marked in Figure~\ref{fig:psp_in_situ} as $t_{\mathrm{c}}^1$, $t_{\mathrm{c}}^2$, and $t_{\mathrm{c}}^3$), which are likely associated with this underlying AR group with mixed polarities. Correspondingly, the differential pitch angle distribution (PAD) of suprathermal electrons with regard to the direction of the magnetic field measured by the Solar Wind Electrons Alphas and Protons (SWEAP) instrument suite \cite{Kasper2016} onboard PSP (at 640 eV; Figure~\ref{fig:psp_in_situ}(a)) shows that they switch from concentrating at around 0$^{\circ}$ before the crossing when $B_{\rm R}>0$ to at around 180$^{\circ}$ after the crossing when $B_{\rm R}<0$. The persistent anti-sunward suprathermal electron population, known as the strahl electrons, suggests that the spacecraft has traversed open field lines with opposite polarities rooted at the solar surface just before and after the HCS crossing. We note that while our 3D MHD model reproduces the general timing and location of this HCS crossing very well, it lacks the resolution and complete information of the lower boundary necessary to predict these detailed field reversals.

Around the field reversal period, multiple bursts of anti-sunward bulk outflows (sometimes also referred to as jets in the literature) are observed by PSP/SWEAP (Figure~\ref{fig:psp_in_situ}(e)). These outflow jets have net speeds of 100--300~km~s$^{-1}$ above the background solar wind speed, comparable to the ambient Alfv\'{e}n speed (about 200--300~km~s$^{-1}$). Such Alfv\'{e}nic outflows have been interpreted as signatures of local reconnection exhausts in the near-Sun HCS \cite{Phan2022,Desai2025}. Soon after the second magnetic polarity reversal $t_{\mathrm{c}}^2$, the suprathermal electron PAD starts to display a counterstreaming pattern in both the sunward and anti-sunward directions (Figure~\ref{fig:psp_in_situ}(a)). Such counterstreaming strahl is commonly interpreted as evidence of closed magnetic connectivity to the Sun at both ends \cite{Gosling2006}. %The absence of persistent sunward bulk flows during this period suggests that, unlike earlier periods, the spacecraft is not in a local HCS reconnection exhaust. 
During this interval, PSP likely traverses a large-scale closed-field region, possibly associated with the streamers in the vicinity of the underlying AR complex \cite{Yardley2024}. 
Alternatively, PSP may pass through a magnetic flux rope formed near the base of the HCS that remains connected to the Sun at both ends \cite{Lewis2026}. Figure~\ref{fig:psp_in_situ}(g) shows a schematic of the inferred magnetic configuration during this crossing period. 
The large-scale closed-field interval encountered by PSP provides a possible connection to the previously reported interplanetary micro-type III burst storms \cite{Morioka2015}. From the minimum frequencies of the bursts, interpreted using a coronal density model, those authors inferred that the emitting electron beams propagated along streamer-associated closed dipolar field lines with apex radii of \(15\)--\(50\,R_\odot\). The similarity raises the possibility that at least some nano-type III bursts we report may represent the high-frequency, low-coronal counterparts of the hectometric micro-type III population. 
Together, these in situ signatures are consistent with the radio observations and modeled magnetic topology that associate the broadly inferred nano-type III source regions with open--closed magnetic boundaries.

\begin{figure}[ht!]
\centering
\includegraphics[width=.95\columnwidth,height=.48\textheight,keepaspectratio]{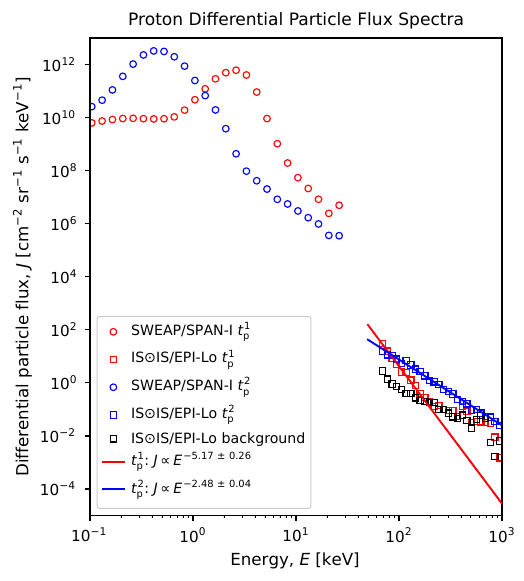}
\caption{{\textbf{Proton differential particle flux spectra measured by the Parker Solar Probe during its crossing of a nano-type-III-burst source region.} Open circles and squares are measurements made by the SWEAP/SPAN-I and IS$\odot$IS/EPI-Lo, respectively. Red and blue colors denote the spectra derived from two selected time periods, marked as $t_{\mathrm{p}}^1$ and $t_{\mathrm{p}}^2$ in Figure~\ref{fig:psp_in_situ}(c), respectively. The first period, $t_{\mathrm{p}}^1$ (2023 September 26 17:40--18:40 UT), is during the field line reversal time, and the second period, $t_{\mathrm{p}}^2$ (2023 September 27 03:50--04:40 UT), is when the spacecraft observed an anti-sunward energetic proton population shortly after the spacecraft crossed the field line reversal region. EPI-Lo fluxes are averaged over available look directions. Both instruments show local fluxes without distance scaling. Black open squares show the mean EPI-Lo background selected at 08:00--08:30 UT on September 27. Red and blue lines show power-law fits over 69.7--198.1 and 69.7--770.8 keV, respectively. Uncertainties on the fitted indices are formal 1$\sigma$ errors from the fit covariance matrix. Source data are provided as a Source Data file.}}\label{fig:psp_p_spec}
\end{figure}

Signatures of the injections of energetic electrons and ions into the near-Sun, young solar wind are also present in the in situ measurements obtained by the PSP during its close solar encounter. First, an enhanced suprathermal ion population with energies up to 1000 keV/nuc is observed during this crossing period by the Energetic Particle Instrument-Low-energy (EPI-Lo) instrument of the Integrated Science Investigation of the Sun (IS$\odot$IS; \cite{McComas2016}) suite onboard PSP (Figures~\ref{fig:psp_in_situ}(c) and (d)). 
The enhanced suprathermal protons on 2023 September 27 from 03 to 06 UT display an evident anti-sunward directivity when the magnetic field polarity is unchanged, and EPI-Lo's 80 detectors have nearly complete coverage of the PAD (Figure~\ref{fig:psp_in_situ}(b)). Figure~\ref{fig:psp_p_spec} shows the omnidirectional differential energy spectra of the protons integrated over two periods with the strongest enhancements ($t_{\mathrm{p}}^1$ and $t_{\mathrm{p}}^2$, marked as white boxes in Figure~\ref{fig:psp_in_situ}(c)), which display power-law tails with spectral indices $\gamma$ of about 5.2 and 2.5, respectively. 
These energetic ions have energies of about three orders of magnitude greater than the available magnetic energy per particle in the local plasma ($B^2/(4\pi n) = m_{\mathrm{i}}v_{\mathrm{A}}^2$, which gives around 0.4--0.9~keV for protons and 1.6--3.6~keV for helium ions, where $B$ is the magnetic field strength, $n$ is the plasma number density, $m_{\mathrm{i}}$ is the ion mass, and $v_{\mathrm{A}}$ is the Alfv\'en speed), suggesting an accelerated ion population with energies well beyond the equilibrium state of the local plasma. Their anti-sunward anisotropy is consistent with energetic ions being freshly injected onto open field lines during interchange reconnection in the low corona, although a local source in the HCS cannot be completely ruled out \cite{Desai2025}.

\begin{figure*}[ht!]
\centering
\includegraphics[width=.98\textwidth,height=.70\textheight,keepaspectratio]{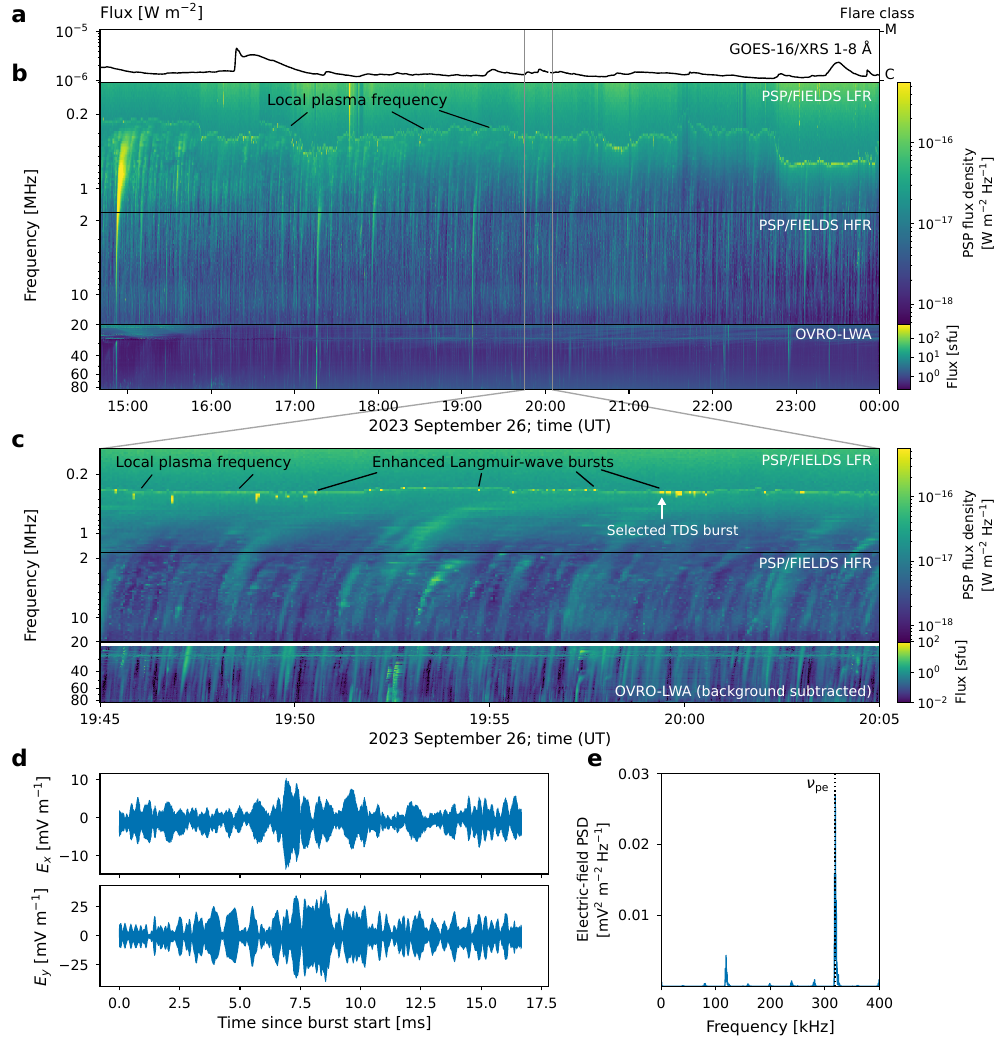}
\caption{\textbf{Enhanced Langmuir wave signatures induced by type-III-radio-burst-emitting energetic electrons reaching the vicinity of the PSP spacecraft on 2023 September 26.} \textbf{a} Soft X-ray 1--8 \AA\ flux observed by the GOES satellite. \textbf{b} Combined radio dynamic spectrum from 100 kHz to 85 MHz obtained by the RFS instrument of PSP/FIELDS and OVRO-LWA. \textbf{c} A 20-minute segment showing enhanced Langmuir wave bursts manifested as short-lived bright signatures near the local electron plasma frequency, suggesting that the type-III-emitting electron beams have arrived in the vicinity of the spacecraft. \textbf{d} High-time-resolution electric field components $E_x$ and $E_y$ measured by the Time Domain Sampler (TDS) of PSP/FIELDS during a selected Langmuir wave burst (indicated by a white arrow in (c)). Elapsed time is measured from the burst start, 19:51:51.972 UT at PSP, corresponding to 19:59:24.814 UT on the shifted display time axis. \textbf{e} Sum of the one-sided electric-field power spectral densities of the two components in (d). The spectrum features a peak near the local plasma frequency ${\nu}_{\mathrm{pe}}=317.9$ kHz inferred from the local electron density, which is marked as a dotted vertical line. A light-travel time difference of 453 s has been added to the PSP/FIELDS data. Source data are provided as a Source Data file.}\label{fig:type3_spec_20230926_psp}
\end{figure*}

Second, the narrow-band signature between 0.2--0.5~MHz, observed by the Radio Frequency Spectrometer (RFS) instrument \cite{Pulupa2017} of PSP/FIELDS, shows many episodes of short-lived enhancements throughout the day (Figure~\ref{fig:type3_spec_20230926_psp}). This narrow-band signature, known as the quasi-thermal noise (QTN), is produced at the local plasma frequency $\nu_{\rm pe}$ at the spacecraft \cite{Meyer-Vernet2017}. A bursty enhancement near $\nu_{\rm pe}$ is a signature of electrostatic Langmuir plasma waves induced by suprathermal electrons arriving at the close vicinity of the spacecraft \cite{Gurnett1976}. Figure~\ref{fig:type3_spec_20230926_psp}(d) shows a 17-millisecond segment of high-time-resolution electric field data obtained by the Time Domain Sampler (TDS) of PSP/FIELDS during an example Langmuir wave burst (indicated by the white arrow in Figure~\ref{fig:type3_spec_20230926_psp}(c)). The spectrum of this burst, shown in Figure~\ref{fig:type3_spec_20230926_psp}(e), as well as those of many other bursts, displays a prominent peak near the local plasma frequency (derived using the QTN spectroscopy method in \cite{Moncuquet2020}), confirming that they are associated with the suprathermal-electron-induced Langmuir waves. The same suprathermal electron population is likely also responsible for generating the type III radio bursts observed by OVRO-LWA and PSP/FIELDS during their propagation from near the solar surface to interplanetary space, with their lowest emission frequency reaching the local plasma frequency. We note that, compared to STEREO-A/WAVES, PSP/FIELDS recorded many more type III radio bursts in the same frequency range, the majority of which extend to $>$20 MHz and have a counterpart in OVRO-LWA's spectrogram. Although PSP has a longitudinal separation of 58$^{\circ}$ from the Earth (Figure~\ref{fig:sc_loc}(b)), the greater occurrence rate is primarily attributed to the much higher effective sensitivity of FIELDS at a close heliocentric distance (about 100 times higher than that at 1 au). Together, these observations provide evidence for continuous injections of energetic electrons from the low corona onto extended magnetic structures reaching the young solar wind with a mixture of open flux and large-scale closed flux.

\section{Discussion}\label{sec:discussion}

Interchange reconnection has been proposed as a possible driver for heating and accelerating the solar wind for both the fast wind in the coronal hole regions \cite{Bale2023, Raouafi2023} and slow wind associated with coronal streamers and active regions \cite{DelZanna2011,Bradshaw2011}. However, a key question remains as to whether such events produce charged particles at high energies, similar to their more energetic counterpart---solar flares. While nonthermal radio emission from the quiescent solar corona has been reported \cite{Mondal2020}, earlier works were unable to localize its origin. The occurrence rate of around 500 events per hour of the nano-type III radio bursts we report exceeds the hard X-ray microflares observed previously by the Reuven Ramaty High Energy Solar Spectroscopic Imager (RHESSI) spacecraft \cite{Hannah2008} by at least two orders of magnitude, entering the regime of (E)UV and soft X-ray transients with nanoflare energies \cite{Aschwanden2000, Parnell2000, Raouafi2023}. Considering that many previously reported nanoflare-like (E)UV/SXR transients have been identified through thermal signatures, and only about 20\% of the RHESSI hard X-ray microflares had discernible nonthermal signatures \cite{Hannah2008}, our detection of numerous nano-type III radio bursts associated with nonthermal particles unveils a new spectrum of small-scale, particle-accelerating events. By detecting faint nano-type III radio bursts occurring at a rate of around 500 per hour well below traditional detection thresholds, we demonstrate that particle acceleration occurs persistently during the two observing intervals and may accompany a substantial fraction of small-scale energy-release events. The results provide strong observational support for solar wind models that rely on nanoflare-like interchange reconnection to heat and accelerate the plasma. 

Previous studies have suggested that, around solar maximum, the majority of the mass flux of the slow solar wind may originate from near the edges of active regions \cite{Brooks2015} where coronal outflows are present \cite{Harra2008}. Our observations of numerous radio-burst-emitting particle injection events from open-closed field boundaries near the active regions support nanoflare-like interchange reconnection as a plausible driver, which accelerates energetic particles and brings them into the interplanetary space along the open field lines. 
Based on the consistent negative frequency drifts observed over a wide range of frequencies from $<$1 MHz up to 87~MHz, the electron beams traced by these bursts likely originate from the low corona at a heliocentric distance of $\lesssim$1.2--1.3\,$R_{\odot}$. Our results provide support for models of the solar wind driven by prevalent interchange reconnection events occurring in the low solar atmosphere due to constant photospheric motions \cite{Fisk1996, Fisk2003,DelZanna2011}, but they do not favor, e.g., a scenario in which the slow wind is solely fueled by materials released from the tip of coronal streamers, since these events take place at much greater coronal heights \cite{Sheeley1997,WangY1998}. 

The in situ measurements made by the PSP in the near-Sun solar wind (at around 20~$R_{\odot}$) when it crosses an open-closed field region hosting the nano-type III radio bursts provide additional evidence consistent with this picture. First, the presence of bursty Langmuir wave signatures near the local plasma frequency where the type III radio bursts terminate suggests that the type-III-burst-emitting suprathermal electrons, which originate from near the solar surface and propagate into the solar wind, have arrived at the vicinity of the spacecraft. Second, energetic ions are also present during this crossing period with a clear anti-sunward directivity. Both signatures are consistent with a solar origin of the energetic electrons and ions. We note that the observed proton spectrogram does not show a time-of-flight dispersion feature, which is expected to be 33 minutes between the arrival time of protons with energies of 400~keV and 70~keV, if they are injected from near the solar surface. However, since a large number of events are occurring (hundreds per hour) in the solar source region at any given time, a clear time-of-flight dispersion feature is not expected in the 10-minute-averaged ion spectrograms.
In addition, while the spectral index of the energetic protons during the field reversal period $t_{\mathrm{p}}^1$ ($\gamma_1$, about 5.2) is similar to the previous report for energetic protons produced by HCS reconnection \cite{Desai2025}, implying possible contribution from local reconnection, the spectral shape of the energetic protons observed during $t_{\mathrm{p}}^2$---when there is no apparent HCS crossing signature---is distinctively harder with spectral index $\gamma_2$ of about 2.5 and extends to higher energies (around 1000~keV). The harder and more energetic proton spectrum is consistent with the fact that the magnetic field in the low coronal source regions is much stronger than the local HCS. As such, the available magnetic energy per particle is at least an order of magnitude greater ($B^2/(4\pi n) = m_{\mathrm{i}}v_{\mathrm{A}}^2\gtrsim 10$~keV in active regions compared to $\lesssim$1~keV in the local HCS), capable of providing much more magnetic energy for accelerating the particles to high energies \cite{Drake2025, Oka2026}. 
Thus, although a local source of the observed in situ energetic ions cannot be ruled out, the multi-faceted observations favor their origin as injections from near the solar surface due to interchange reconnection.

By bridging high-sensitivity remote-sensing radio observations of numerous energetic-electron-beam signatures in the middle corona, global MHD modeling of the open--closed magnetic topology, and near-Sun in situ particle measurements, the cross-regime evidence supports a scenario in which frequent interchange reconnection events inject energetic particles and feed the solar wind. Event-resolved studies have shown that minifilament eruptions and associated jets can produce regular type III bursts when the erupting field interacts with surrounding open flux (e.g., \cite{Krucker2011b, Hong2017}), while smaller but much more frequent jetlets have been proposed as analogous interchange-reconnection events \cite{Sterling2020, Raouafi2023}. The nano-type III burst population reported here may include the nonthermal manifestations of such small-scale eruptive processes. However, the radio data themselves do not reveal whether each burst is accompanied by a resolved eruption or jet, and the high event rate and limited angular resolution preclude unambiguous event-by-event associations. The population may therefore span a continuum from miniature eruptive events to non-eruptive bursty reconnection; distinguishing these contributions, as well as any event-by-event connection to near-Sun magnetic structures such as switchbacks \cite{Kasper2019}, will require future coordinated multiwavelength remote-sensing and in situ studies.

Owing to the coherent radiation nature of the radio bursts, it is not straightforward to estimate, from the bursts alone, the total amount of energy and momentum injected into the open field by these interchange reconnection events. Nevertheless, assuming a dimensionless reconnection rate of order 0.01, as inferred for a fast-wind source region \cite{Bale2023}, a magnetic field strength of 16 G from an empirical active-region coronal magnetic field model \cite{Dulk1978} at 1.1~$R_{\odot}$, and a low-coronal Alfv\'{e}n speed of 1000~km~s$^{-1}$, an illustrative order-of-magnitude estimate of the magnetic energy flux $F = 0.01v_{\mathrm{A}}B^2/(4\pi)$ is about $2\times 10^7\ \mathrm{erg}\ \mathrm{cm}^{-2}\ \mathrm{s}^{-1}$. This flux would be sufficient to power the solar wind with a filling factor of 1--10\%, yielding a spatially averaged global energy flux of order $10^5$--$10^6\, \mathrm{erg}\,\mathrm{cm}^{-2}\,\mathrm{s}^{-1}$.
The inferred energy flux, however, remains sensitive to the assumed coronal parameters, reconnection rate, and filling factor.

While most of the nano-type III radio bursts we report appear to originate from active regions, it remains an open question whether such events are ubiquitous throughout the solar atmosphere at all times, in both slow and fast wind regions. We conjecture that although ubiquitous interchange reconnection may as well exist, since the magnetic field is much weaker and less complex outside such active regions, the events may be much less energetic or less efficient in accelerating particles, making such detections more challenging. In addition, while the global topology of open-closed field regions, as revealed by the 3D MHD model, outlines where interchange reconnection is structurally permitted, the actual triggering of bursty reconnection requires localized, time-dependent magnetohydrodynamic driving—such as photospheric motions, or small-scale flux emergence. Boundaries subjected to active local driving may manifest as clusters of nano-type III bursts, whereas structurally similar boundaries that lack sufficient local stress may remain stable and radio-quiet. These conditions may explain why nano-type III bursts are only observed in certain open-closed field regions. Future advances call for observations with sensitive radio imaging spectroscopy over a wide range of frequencies, particularly those extending to higher frequencies to probe the lower corona where these interchange reconnection events occur (with, e.g., the Frequency Agile Solar Radiotelescope \cite{Gary2023}).

\newpage

\section*{Methods}\label{sec11}
\subsubsection*{OVRO-LWA Observations and Data Analysis}
OVRO-LWA is a radio array located in Owens Valley, California, USA, operating in the meter-decameter wavelength range (13.4--86.9 MHz). OVRO-LWA shares the same antenna design as the first LWA station in New Mexico \cite{Taylor2012}. After completing a major expansion in 2023, it now consists of 352 cross-dipole antennas distributed over a 1.6 km $\times$ 2 km footprint, with the longest unprojected baseline length of 2.366 km. The angular resolution is about $7'$ at 80 MHz, and scales inversely with frequency. 

OVRO-LWA's field of view encompasses the entire sky, addressing a variety of topics ranging from exoplanet magnetospheres and exo-space weather \cite{Davis2025}, radio counterpart of gravitational wave events \cite{Kosogorov2025}, cosmological studies \cite{Eastwood2019}, cosmic ray detections \cite{Plant2022}, to solar and heliospheric sciences \cite{ChenX2025, Mondal2025a, Mondal2025b, ZhangP2025}. The array operates in three simultaneous observing modes relevant for solar studies: 1) Standard interferometric imaging with the full array (352 elements) across 4096 spectral channels (24 kHz per channel) at a 10-second cadence. 2) Bursty interferometric imaging with a subset of 48 antennas in 1024 spectral channels (96 kHz per channel) at a 0.1-second cadence. 3) Beamforming dynamic spectroscopy (non-imaging) mode in 4096 spectral channels (24 kHz per channel) at a 64-millisecond cadence. For solar studies, OVRO-LWA's frequency range generally probes the Sun's low to middle corona with a heliocentric distance range of about 1.2--2~$R_{\odot}$, although certain solar transients may be seen out to $>$7~$R_{\odot}$ \cite{Mondal2025a, Mondal2025b}.

In this work, we utilize OVRO-LWA solar data from the standard interferometric imaging and beamforming dynamic spectroscopy modes obtained on 2023 May 2 and 2023 September 26. Due to the presence of strong radio frequency interference (RFI) at the lowest frequency channels, we use 22--87 MHz for dynamic spectroscopy and 30--85 MHz for spectral imaging analysis. For the standard interferometric imaging data, after initial flagging, we calibrated the visibilities using calibration solutions derived from observations made before sunrise when Cassiopeia A and Cygnus A were both visible in the sky. Next, we performed self-calibration on the Sun (one round of amplitude and phase solutions was applied) and subtracted all non-solar sources from the visibilities. Spectral imaging was conducted using the self-calibrated visibilities. Image deconvolution for each 10-second integration was executed with the \textsc{WSClean} software \cite{offringa-wsclean-2014}, utilizing the Briggs weighting scheme (with a robust parameter of $-0.5$). A frequency-averaging factor of 16 was applied, yielding an effective frequency resolution of 0.384 MHz for the final spectral images. The data used for this work were gathered during the commissioning phase of the array expansion, and not all 352 antennas were in the array. At the time of the observations, 260 and 340 antennas, respectively, were operational and had good calibration solutions on 2023 May 2 and 2023 September 26, respectively. The beamforming data were binned to a 0.128-second time resolution and 0.192 MHz frequency resolution before the data analysis. The absolute flux was also calibrated in a manner similar to the interferometric data.

The predicted sensitivity of OVRO-LWA's standard interferometric imaging mode utilizing the full array with 10-s integration and 0.384 MHz bandwidth of the cold sky is about 1.0--1.5 Jy \cite{Kosogorov2025}. Various effects, including the reduced number of antennas available during the commissioning phase, the presence of a strong source (the Sun) in the field of view, imperfect calibration and self-calibration solutions, and a moderate image deconvolution depth, result in greater noise. The root-mean-square (r.m.s.) intensity variation in source-free regions of the deconvolved solar images is about 10 Jy, which we adopt as our noise estimate $\sigma_I$. The beamforming data with the adopted frequency and time binning factors also yield a similar level of noise. Clear detection of a weak source requires at least 5$\sigma_I$, or 50 Jy. Thus, the weakest burst detected in our imaging and dynamic spectral data is about 0.005 sfu (solar flux unit; 1 sfu = $10^4$ Jy).

Detection of type III bursts in OVRO-LWA's radio dynamic spectra is performed using an automatic peak-finding algorithm aided by manual vetting. First, we produce a radio light curve by averaging the intensity in a selected frequency range. An example 5-min-duration light curve in 45--55 MHz is shown as the blue curve in Supplementary Fig.~\ref{extfig:type3_detect}(a). We then subtract a smooth background from the original light curve constructed using a running minimum method with a 60-s window (the background is shown as the black dashed curve in Supplementary Fig.~\ref{extfig:type3_detect}(a)), resulting in a background-subtracted light curve shown in Supplementary Fig.~\ref{extfig:type3_detect}(c). Then, we use the \texttt{find\_peaks} algorithm available in \textsc{SciPy} \cite{2020SciPy-NMeth} to locate the local maxima in the light curve and extract their peak times and flux. The identified peaks are marked as orange crosses in Supplementary Fig.~\ref{extfig:type3_detect}. For each peak found in the background-subtracted light curve, correspondence with a recognizable type III burst in the dynamic spectrum is evident. To further validate the peak finding results, we adopt the spectral kurtosis (SK) statistical method \cite{Nita2010} in the frequency domain (within the selected frequency range) to construct the corresponding SK time profile, shown in Supplementary Fig.~\ref{extfig:type3_detect}(b). The SK values are normalized to have a background level of unity, and the peak-finding algorithm is set to detect peaks with a minimum prominence of 0.007, or about 5 times the theoretical probability of false alarm level of 0.0013 \cite{Nita2010}. The bursts identified in the SK time profile are shown as magenta open circles. Visual inspection suggests that while the peak-finding method works well on both the flux and SK light curves, the latter has a slightly better performance as it effectively suppresses and normalizes the background, allowing the peak-finding algorithm to perform more robustly. Thus, we elect to adopt the results from the SK peak-finding approach.

For each detected event, the peak flux \(S\) is defined as the maximum background-subtracted flux in the 45–55 MHz light curve. We construct the differential peak-flux distribution \(f(S)=\mathrm{d}N/\mathrm{d}S\) using logarithmically spaced flux bins. Specifically, for a bin spanning \(S_i\) to \(S_{i+1}\), the number of detected bursts \(N_i\) is divided by the bin width to give \(f(S)=N_i/(S_{i+1}-S_i)\), evaluated at the bin center \(S=(S_i+S_{i+1})/2\). We determine the power-law index by fitting \(f(S)=AS^{-\alpha}\) using unweighted least squares in log--log space over 0.2--40 sfu, where $A$ is the normalization and $\alpha$ is the power-law index. The lower bound corresponds to the approximate completeness threshold, below which the distribution turns over because of detection incompleteness. The upper bound excludes the sparsely populated high-flux tail, where individual bins contain too few events for a stable fit. The quoted \(1\sigma\) uncertainties are derived from the fit covariance matrix.

We tested the robustness of the inferred event rates and differential peak-flux indices against variations in the detection and background-subtraction parameters. Varying the SK peak-prominence threshold to 0.0013, 0.007 (the nominal value), and 0.013 yields occurrence rates of 583, 557, and 523 bursts hr\(^{-1}\), respectively, on 2023 May 2, and 549, 513, and 470 bursts hr\(^{-1}\) on 2023 September 26. These thresholds correspond approximately to 1, 5, and 10 times the theoretical false-alarm level of 0.0013. At the nominal prominence threshold of 0.007, varying the running-minimum background window from 30~s to 240~s yields rates of 556--557 bursts hr\(^{-1}\) and 512--513 bursts hr\(^{-1}\) for the two dates, respectively. Over these parameter variations, the fitted indices remain within \(\alpha=2.24\)--2.26 and \(2.17\)--2.26 for 2023 May 2 and 2023 September 26, respectively, consistent with their nominal values within the quoted \(1\sigma\) uncertainties. Thus, although the precise number of the detected events depends modestly on the adopted prominence threshold and background window, the occurrence rate remains of order 500 bursts hr\(^{-1}\), and the fitted peak-flux distributions are insensitive to the tested parameter choices.

To identify and precisely locate discrete radio sources in each OVRO-LWA image, we first applied the \texttt{find\_peaks} function in \texttt{Photutils}, an Astropy-affiliated Python package \cite{Bradley2022}, to detect peak intensity locations in pixel coordinates $(x, y)$. This method efficiently identifies local maxima of sources that are sufficiently distinct from the background. To refine these initial positions and achieve subpixel accuracy, we then perform a quadratic fit around each detected peak. This centroiding approach accounts for the local intensity distribution, improving the accuracy of source localization beyond the native pixel resolution of the image. Such a centroid-finding procedure has been applied to all images from 30 to 83 MHz at all times from 16:26 UT to 23:14 UT on 2023 May 2 and 16:00 UT to 23:00 UT on 2023 September 26. To ensure sufficient position accuracy of the centroid locations, a flux threshold of $I > 10 \sigma_I$ is used. We also limit the source detection to sources that are brighter than 1/30 of the peak brightness in each image, to ensure that the detections are not dynamic-range-limited. Figure~\ref{fig:type3_imaging} shows examples of the detected source centroids at a few selected frequencies at two different times. The collections of all the detected centroids for 2023 May 2 and 2023 September 26 are shown in Figure~\ref{fig:type3_cents_2days}. They are colored from dark purple to yellow in decreasing frequency. 

Radio-wave refraction and scattering by coronal density inhomogeneities can broaden and displace the apparent type III source centroids, generally biasing their inferred radial positions toward greater heights \cite{Bastian1994,Kontar2017b}. Together with the lack of imaging coverage above 87~MHz, these propagation effects prevent precise localization of the electron-beam acceleration sites through downward extrapolation of the observed trajectories. We therefore compare the inferred source regions only with the large-scale modeled coronal topology.

We convert the observed radio frequency to density using \(\nu=s\nu_{\rm pe}\), where \(s=1\) for fundamental and \(s=2\) for harmonic emission. For the quoted height constraint, in addition to comparison with off-limb sources in the radio images, we assume fundamental emission and compare the resulting density with nine coronal density models referenced in \cite{Mercier2015}. These models place the 87 MHz source, which corresponds to $n_{\mathrm{e}}$ of approximately $0.93\times 10^8$~cm$^{-3}$ for fundamental plasma emission, at heliocentric distances $r$ of approximately 1.05--1.3~$R_{\odot}$, for which we conservatively quote \(r\lesssim1.3\,R_\odot\). The harmonic assumption would reduce the inferred density by a factor of four and shift the corresponding height outward to \(r\lesssim1.5\,R_\odot\). Because radio scattering biases apparent sources outward, we use these calculations only to place an upper-limit constraint on the height of the electron acceleration region.

\subsection*{PSP Data Analysis}
The $\lesssim$20 MHz radio dynamic spectrum shown in Figure~\ref{fig:type3_spec_20230926_psp} is obtained by the Radio Frequency Spectrometer (RFS) instrument \cite{Pulupa2017} as part of the FIELDS \cite{Bale2016} instrument suite on board PSP. The operational frequency range of RFS is 10 kHz--19.2 MHz, which is subdivided into the Low-Frequency Receiver (LFR; 10 kHz–1.7 MHz) and High-Frequency Receiver (HFR; 1.3 MHz--19.2 MHz) ranges. On 2023 September 26, PSP made a close encounter during its 17th perihelion, with a heliocentric distance of only 0.095 au (or 20.4 solar radii) at 18 UT. The close distance boosted the effective sensitivity of the instrument by a factor of $\gtrsim$100 (compared to 1 au), allowing the low-frequency extension of many of the OVRO-LWA type III radio bursts visible in RFS's dynamic spectrum (Figure~\ref{fig:type3_spec_20230926_psp}(c)). The high-time-resolution timeseries data shown in Figure~\ref{fig:type3_spec_20230926_psp}(d), which feature a Langmuir wave burst event, are collected by the Time Domain Sampler instrument (TDS) onboard FIELDS \cite{Bale2016}. Waveform events recorded by TDS are triggered by their peak values. The approximate electric field values are converted from the differential voltages recorded by FIELDS's four orthogonal voltage probes (V1-V2 and V3-V4) using an empirical method $E = V/(GL_{\rm eff})$, where $E$ is the estimated electric field, $V$ is the measured differential voltage, $G=0.32$ is the adopted antenna gain, and $L_{\mathrm{eff}}=3.3$~m is the effective antenna length \cite{Pulupa2017,Page2022}. The power spectrum of the example burst shown in Figure~\ref{fig:type3_spec_20230926_psp}(e) is made by first resampling the timeseries data with a constant rate of 0.8 MSa/s, and then calculating the power spectral density using a fast Fourier transform method \cite{Welch1967} implemented in \texttt{SciPy}'s \texttt{welch} function. The radial magnetic field data shown in Figure~\ref{fig:psp_in_situ}(f) are taken by the fluxgate magnetometers instrument (MAG) onboard FIELDS \cite{Bale2016} with a 1-minute cadence. The values shown are multiplied by the square of the radial heliocentric distance $r^2$.

The suprathermal electron measurements are made by the Solar Wind Electrons Alphas and Protons (SWEAP) instrument suite \cite{Kasper2016} onboard PSP. The 640 eV energetic electron pitch angle distribution data shown in Figure~\ref{fig:psp_in_situ}(a) are taken from SWEAP's Solar Probe Analyzer (SPAN-Electron)'s level 3 data product, binned to a 1-min cadence. 
The low-energy proton and radial wind speed $v_r$ measurements are made by the SWEAP's SPAN-Ion instrument. Its level 3 data product is used and binned to a 1-minute cadence. 

The energetic ion measurements are made by the Energetic Particle Instrument-Low energy (EPI-Lo) instrument of the Integrated Science Investigation of the Sun (IS$\odot$IS) suite \cite{McComas2016} onboard PSP. EPI-Lo measures energetic ions that enter each one of its 80 apertures from 20 keV/nucleon to 15 MeV total energy. For this study, we utilize the Channels P and C data in the publicly available level 2 ion composition data products. The Channels P and C data are so-called triple-coincidence products, meaning that all the recorded ions have energies that correspond to a time of flight across the start and stop foils in the instrument, together with a valid signal in the solid state detector (SSD) located directly behind the stop foil to register the residual energy. The use of the triple-coincidence products makes sure that the recorded signal has minimal background contribution, particularly in the possible presence of a substantial population with the nuclear charge number $Z>1$. The energetic proton PADs shown in Figure~\ref{fig:psp_in_situ}(b) are then binned to a 10-minute cadence and summed over all the valid energy bins between 80--400~keV. Similarly, the energetic proton and helium differential energy spectra shown in Figures~\ref{fig:psp_in_situ}(c) and (d) are binned to a 10-minute cadence and summed over all the look directions. The results are then multiplied by $r^2$ to account for the distance variations during the perihelion.

\subsection*{Data availability}
OVRO-LWA data used in this study comprise beamforming dynamic spectra and fine-channel solar images acquired on 2023 May 2 and September 26. These data are publicly available through the OVRO-LWA Solar Data Archive at \url{https://www.ovsa.njit.edu/lwa/}. PSP/FIELDS, SWEAP, and IS$\odot$IS data acquired during 2023 September 26--28 are publicly available through NASA Coordinated Data Analysis Web at \url{https://cdaweb.gsfc.nasa.gov/}; the specific data products used are identified in Methods, subsection ``PSP Data Analysis.'' The thermodynamic coronal MAS model outputs for Carrington Rotations 2270 and 2275 are publicly available from Predictive Science Inc. at \url{https://www.predsci.com/mhdweb/}. Source data are provided with this paper and are available
on Figshare at \url{https://doi.org/10.6084/m9.figshare.33359529}. The Source Data workbook contains the numerical data underlying the light curves, burst flux distributions, radio-source centroid plots, particle distributions and spectra, and electric- and magnetic-field measurements in Figures~\ref{fig:type3_spec}, \ref{fig:type3_dist}, \ref{fig:type3_cents_2days}, \ref{fig:psp_crossing}, \ref{fig:psp_in_situ}, \ref{fig:psp_p_spec}, and \ref{fig:type3_spec_20230926_psp}, and Supplementary Figure~\ref{extfig:type3_detect}.

\subsection*{Code availability}
This study made use of the open-source Python packages NumPy~\cite{Harris2020} and SciPy~\cite{2020SciPy-NMeth} for numerical and scientific computing; Astropy~\cite{astropy2022} and SunPy~\cite{sunpy_community2020} for astronomical and solar-data analysis; suncasa (\url{https://github.com/suncasa/suncasa-src}) for solar-radio data processing; pfsspy~\cite{Stansby2020} for potential-field source-surface modeling; scikit-image~\cite{vanderWalt2014} for image processing; and Photutils~\cite{Bradley2022} for source detection. The OVRO-LWA solar processing pipeline is available at \url{https://github.com/ovro-eovsa/ovro-lwa-solar}; CASA at \url{https://casa.nrao.edu/}; WSClean at \url{https://gitlab.com/aroffringa/wsclean}; and MAS at \url{https://github.com/predsci/MAS}.
Custom analysis scripts used in this study, including those for type III radio burst detection, statistical analysis, radio-source centroiding, PSP data analysis, and magnetic-field tracing, are available from the corresponding author upon request. These scripts depend on instrument-specific data formats rather than portable standalone software packages.

\section*{Acknowledgements}

We thank Dr. Säm Krucker for providing the initial PSP/FIELDS data, Dr. Marc Pulupa for guidance on using the PSP/FIELDS data, and Dr. Pascal Demoulin for helpful discussions. Resources supporting the MHD modeling work were provided by the NASA High-End Computing (HEC) Program through the NASA Advanced Supercomputing (NAS) Division at Ames Research Center. The authors are grateful to the SDO, SOHO/LASCO, and GOES-R/SUVI teams for making their data publicly available. PSP was designed, built, and is operated by the Johns Hopkins Applied Physics Laboratory as part of NASA’s Living With a Star (LWS) program. We acknowledge the use of PSP/FIELDS, PSP/SWEAP, and PSP/IS$\odot$IS data, which are made publicly available by the respective instrumentation teams. Part of this research was carried out at the Jet Propulsion Laboratory, California Institute of Technology, under NASA contract 80NM0018D0004. 

\subsection*{Funding}
B.~C., S.~M., D.~G., and G.~H. were supported by the National Aeronautics and Space Administration (NASA) LWS Science grant 80NSSC24K1116. B.~C. and M.~W. received additional support from the National Science Foundation (NSF) grant AGS-2229338. C.~D. was supported by the NASA LWS Science grant 80NSSC22K1021 and LWS Strategic Capabilities grant 80NSSC22K0893. P.~Z. acknowledges support from the NASA LWS Jack Eddy Postdoctoral Fellowship Program, administered by University Corporation for Atmospheric Research (UCAR)'s Cooperative Programs for the Advancement of Earth System Science (CPAESS) under award 80NSSC22M0097. S.~Y. was supported by NASA Heliophysics Early Career Investigator Program grant 80NSSC21K0623. The OVRO-LWA expansion project was supported by NSF under grant AST-1828784. OVRO-LWA operations for solar and space weather sciences are supported by NSF under grant AGS-2436999.

\subsection*{Author contributions}
B.~C. conceived and led the study and carried out the bulk of data analysis, interpretation, and manuscript preparation tasks. S.~M., P.~Z., D.~G., and S.~Y. contributed to the OVRO-LWA solar observations and software development for data processing and calibration. M.~W. and C.~C. performed the PSP data reduction and analysis. A.~K., P.~Z., and G.~N. contributed to the type III radio burst detection and statistical analysis. C.~D. provided the 3D global MHD simulations and contributed to the interpretation. G.~H. (Gregg Hallinan) led the OVRO-LWA expansion project. M.~A., J.~B., R.~B., M.~C., X.~C., S.~C., L.~D., I.~D., J.~D., K.~E., C.~H., G.~H. (Greg Hellbourg), J.~H., R.~H., D.~H., M.~H., Y.~H., A.~I., D.~C.~J., G.~K., J.~T.~K., M.~K., N.~K., J.~L., C.~L., N.~M., B.~O., K.~P., C.~P., T.~P., V.~P., A.~R., A.~R.-W., J.~S., G.~T., J.~T., M.~V., A.~V., S.~W., and D.~W. contributed to the construction and commissioning of the OVRO-LWA expansion project.

\subsection*{Competing Interests}
The authors declare no competing interests.

\clearpage
% BEGIN EMBEDDED BIBLIOGRAPHY
\begingroup
\renewcommand{\bibnumfmt}[1]{#1.\enspace}

\endgroup
% END EMBEDDED BIBLIOGRAPHY

\begin{figure*}[ht!]
\centering
\renewcommand{\figurename}{Supplementary Figure}
\renewcommand{\theHfigure}{supp.1}
\figurenum{1}
\includegraphics[width=.98\textwidth,height=.60\textheight,keepaspectratio]{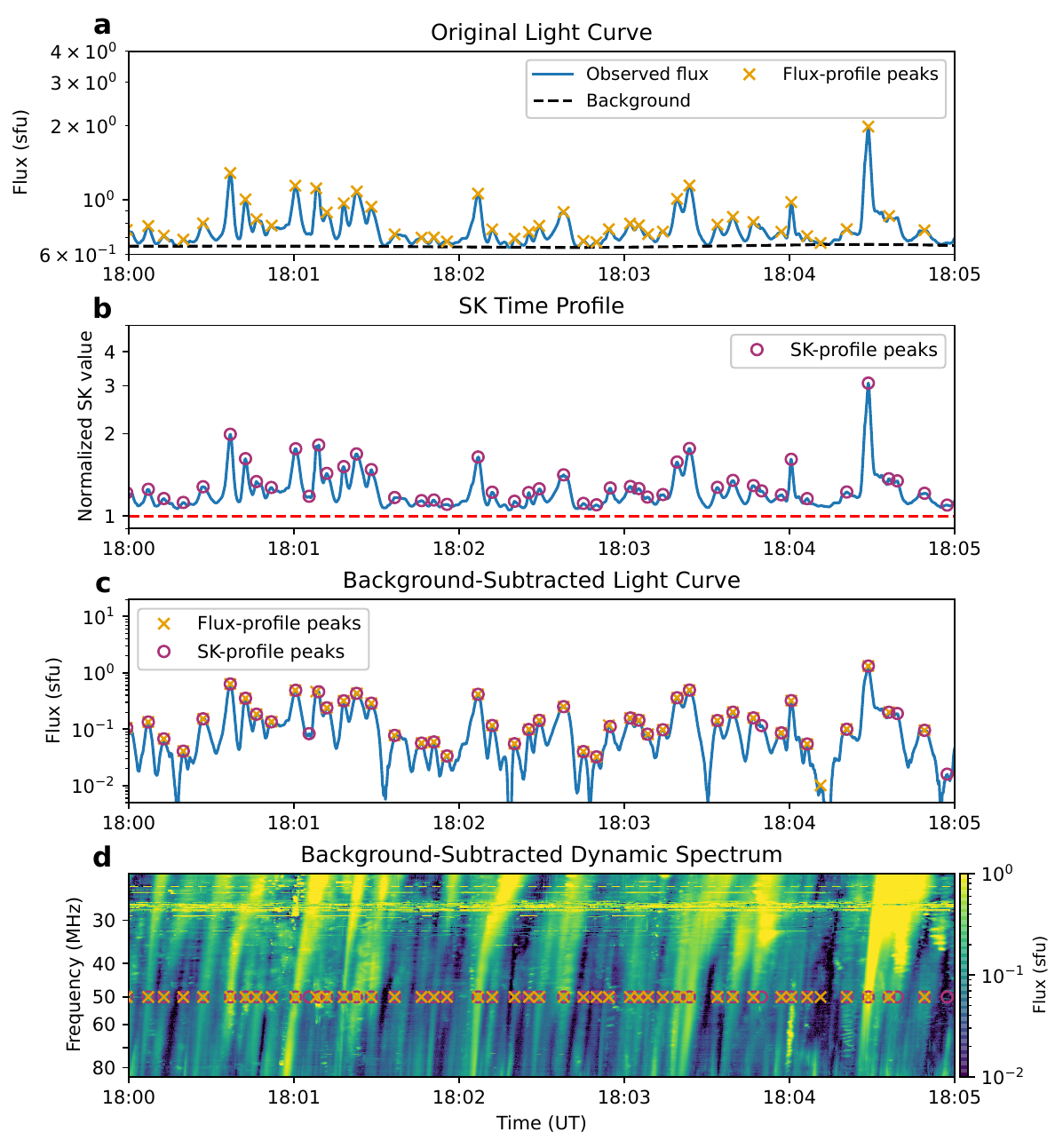}
\caption{\textbf{Detecting type III radio bursts from the beamforming radio dynamic spectrum.} \textbf{a} Original light curve in an example 5-min period on 2023 September 26, obtained by taking the average flux in 45--55 MHz with OVRO-LWA. The blue curve shows the observed radio flux density. The black dashed curve is the background. \textbf{b} Spectral kurtosis (SK) time profile. The horizontal red line indicates the normalized background SK value. \textbf{c} Background-subtracted light curve. \textbf{d} Background-subtracted dynamic spectrum, computed by subtracting a 60-s running minimum at each frequency. Orange crosses and magenta open circles mark the identified peaks using the background-subtracted light curve and the SK time profile, respectively. In (d), symbols are placed at 50 MHz to indicate detection times. Source data are provided as a Source Data file.}\label{extfig:type3_detect}
\end{figure*}

% BEGIN SUPPLEMENTARY MOVIE 1 SNAPSHOT
\clearpage
\onecolumngrid
\begin{figure}[ht!]
\centering
\renewcommand{\figurename}{Supplementary Movie}
\renewcommand{\theHfigure}{movie.1}
\figurenum{1}
\includegraphics[width=.70\textwidth,height=.70\textheight,keepaspectratio]{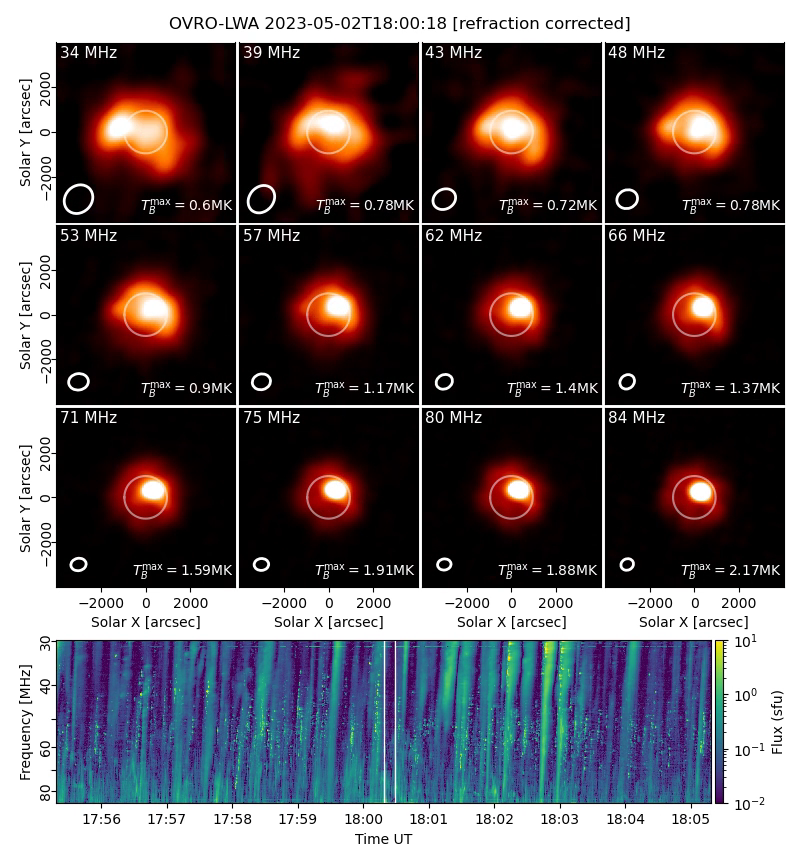}
\caption{\textbf{OVRO-LWA imaging spectroscopy of weak type III radio bursts on 2023 May 2.} Snapshot at 18:00:18 UT from the animation covering 17:40--18:10 UT. The upper three rows show refraction-corrected full-Sun radio images at 12 frequencies between 34 and 84 MHz, obtained with 10-s integrations. The observing frequency and peak brightness temperature $T_{\mathrm{B}}^{\max}$ in megakelvin (MK) are indicated in each panel. The central white circle outlines the optical solar limb, and the white ellipse at the lower left shows the synthesized beam. The lower panel shows the corresponding beamforming radio dynamic spectrum; the white box marks the displayed imaging interval. The full movie is available at \href{https://www.ovsa.njit.edu/publications/chen_natcomm_2026/Supplementary_Movie_1.mp4}{this link}.}\label{movie:type3_imaging}
\end{figure}
% END SUPPLEMENTARY MOVIE 1 SNAPSHOT


\begin{thebibliography}{107}

\bibitem{Cranmer2017}
Cranmer, S. R., Gibson, S. E. \& Riley, P. Origins of the {ambient} {solar} {wind}: {implications} for {space} {weather}. \textit{Space Sci. Rev.} \textbf{212,} 1345--1384 (2017).

\bibitem{Krieger1973}
{Krieger}, A. S., {Timothy}, A. F. \& {Roelof}, E. C. A coronal hole and its identification as the source of a high velocity solar wind stream. \textit{Sol. Phys.} \textbf{29,} 505--525 (1973).

\bibitem{Zirker1977}
{Zirker}, J. B. Coronal holes and high-speed wind streams. \textit{Rev. Geophys. Space Phys.} \textbf{15,} 257--269 (1977).

\bibitem{Schwadron1999}
{Schwadron}, N. A., {Fisk}, L. A. \& {Zurbuchen}, T. H. Elemental fractionation in the slow solar wind. \textit{Astrophys. J.} \textbf{521,} 859--867 (1999).

\bibitem{vonsteiger2000}
{von Steiger}, R. et al. Composition of quasi-stationary solar wind flows from Ulysses/Solar Wind Ion Composition Spectrometer. \textit{J. Geophys. Res.} \textbf{105,} 27217--27238 (2000).

\bibitem{Antiochos2011}
{Antiochos}, S. K., {Miki{\'c}}, Z., {Titov}, V. S., {Lionello}, R. \& {Linker}, J. A. A model for the sources of the slow solar wind. \textit{Astrophys. J.} \textbf{731,} 112 (2011).

\bibitem{Abbo2016}
{Abbo}, L. et al. Slow solar wind: observations and modeling. \textit{Space Sci. Rev.} \textbf{201,} 55--108 (2016).

\bibitem{Parker1958}
{Parker}, E. N. Dynamics of the interplanetary gas and magnetic fields. \textit{Astrophys. J.} \textbf{128,} 664--676 (1958).

\bibitem{Gringauz1960}
{Gringauz}, K. I., {Bezrokikh}, V. V., {Ozerov}, V. D. \& {Rybchinskii}, R. E. A study of the interplanetary ionized gas, high-energy electrons and corpuscular radiation from the Sun by means of the three-electrode trap for charged particles on the second Soviet cosmic rocket. \textit{Sov. Phys. Dokl.} \textbf{5,} 361--364 (1960).

\bibitem{Neugebauer1962}
{Neugebauer}, M. \& {Snyder}, C. W. Solar plasma experiment. \textit{Science} \textbf{138,} 1095--1097 (1962).

\bibitem{Neugebauer1966}
{Neugebauer}, M. \& {Snyder}, C. W. Mariner 2 observations of the solar wind, 1, average properties. \textit{J. Geophys. Res.} \textbf{71,} 4469--4484 (1966).

\bibitem{Verscharen2019}
{Verscharen}, D., {Klein}, K. G. \& {Maruca}, B. A. The multi-scale nature of the solar wind. \textit{Living Rev. Sol. Phys.} \textbf{16,} 5 (2019).

\bibitem{Viall2020}
Viall, N. M. \& Borovsky, J. E. Nine {outstanding} {questions} of {solar} {wind} {physics}. \textit{J. Geophys. Res. Space Phys.} \textbf{125,} e2018JA026005 (2020).

\bibitem{WangY2024}
{Wang}, Y.-M. Coronal holes, footpoint reconnection, and the origin of the slow (and fast) solar wind. \textit{Sol. Phys.} \textbf{299,} 54 (2024).

\bibitem{Fisk1999}
{Fisk}, L. A., {Schwadron}, N. A. \& {Zurbuchen}, T. H. Acceleration of the fast solar wind by the emergence of new magnetic flux. \textit{J. Geophys. Res.} \textbf{104,} 19765--19772 (1999).

\bibitem{Bale2023}
{Bale}, S. D. et al. Interchange reconnection as the source of the fast solar wind within coronal holes. \textit{Nature} \textbf{618,} 252--256 (2023).

\bibitem{Higginson2017}
{Higginson}, A. K., {Antiochos}, S. K., {DeVore}, C. R., {Wyper}, P. F. \& {Zurbuchen}, T. H. Formation of heliospheric arcs of slow solar wind. \textit{Astrophys. J. Lett.} \textbf{840,} L10 (2017).

\bibitem{Fisk1996}
{Fisk}, L. A. Motion of the footpoints of heliospheric magnetic field lines at the Sun: implications for recurrent energetic particle events at high heliographic latitudes. \textit{J. Geophys. Res.} \textbf{101,} 15547--15554 (1996).

\bibitem{Fisk1998}
Fisk, L. A., Schwadron, N. A. \& Zurbuchen, T. H. On the {slow} {solar} {wind}. \textit{Space Sci. Rev.} \textbf{86,} 51--60 (1998).

\bibitem{DelZanna2011}
{Del Zanna}, G., {Aulanier}, G., {Klein}, K.-L. \& {T{\"o}r{\"o}k}, T. A single picture for solar coronal outflows and radio noise storms. \textit{Astron. Astrophys.} \textbf{526,} A137 (2011).

\bibitem{Bradshaw2011}
{Bradshaw}, S. J., {Aulanier}, G. \& {Del Zanna}, G. A reconnection-driven rarefaction wave model for coronal outflows. \textit{Astrophys. J.} \textbf{743,} 66 (2011).

\bibitem{Chitta2023}
{Chitta}, L. P. et al. Picoflare jets power the solar wind emerging from a coronal hole on the Sun. \textit{Science} \textbf{381,} 867--872 (2023).

\bibitem{Raouafi2023}
{Raouafi}, N. E. et al. Magnetic reconnection as the driver of the solar wind. \textit{Astrophys. J.} \textbf{945,} 28 (2023).

\bibitem{Savcheva2007}
{Savcheva}, A. et al. A study of polar jet parameters based on Hinode XRT observations. \textit{Publ. Astron. Soc. Jpn.} \textbf{59,} S771--S778 (2007).

\bibitem{Cranmer2010}
{Cranmer}, S. R. \& {van Ballegooijen}, A. A. Can the solar wind be driven by magnetic reconnection in the Sun's magnetic carpet? \textit{Astrophys. J.} \textbf{720,} 824--847 (2010).

\bibitem{Aschwanden2000}
{Aschwanden}, M. J. et al. Time variability of the ``quiet'' Sun observed with TRACE. II. physical parameters, temperature evolution, and energetics of extreme-ultraviolet nanoflares. \textit{Astrophys. J.} \textbf{535,} 1047--1065 (2000).

\bibitem{Testa2014}
{Testa}, P. et al. Evidence of nonthermal particles in coronal loops heated impulsively by nanoflares. \textit{Science} \textbf{346,} 1255724 (2014).

\bibitem{Wild1950}
{Wild}, J. P. Observations of the spectrum of high-intensity solar radiation at metre wavelengths. III. isolated bursts. \textit{Aust. J. Sci. Res. A} \textbf{3,} 541--557 (1950).

\bibitem{Reid2014}
{Reid}, H. A. S. \& {Ratcliffe}, H. A review of solar type III radio bursts. \textit{Res. Astron. Astrophys.} \textbf{14,} 773--804 (2014).

\bibitem{ChenB2013}
{Chen}, B. et al. Tracing electron beams in the Sun's corona with radio dynamic imaging spectroscopy. \textit{Astrophys. J. Lett.} \textbf{763,} L21 (2013).

\bibitem{Krucker2011b}
{Krucker}, S., {Kontar}, E. P., {Christe}, S., {Glesener}, L. \& {Lin}, R. P. Electron acceleration associated with solar jets. \textit{Astrophys. J.} \textbf{742,} 82 (2011).

\bibitem{Tun2015}
{Tun Beltran}, S. D., {Cutchin}, S. \& {White}, S. A new look at type-III bursts and their use as coronal diagnostics. \textit{Sol. Phys.} \textbf{290,} 2423--2437 (2015).

\bibitem{Mondal2020}
{Mondal}, S., {Oberoi}, D. \& {Mohan}, A. First radio evidence for impulsive heating contribution to the quiet solar corona. \textit{Astrophys. J. Lett.} \textbf{895,} L39 (2020).

\bibitem{Sharma2022}
{Sharma}, R., {Oberoi}, D., {Battaglia}, M. \& {Krucker}, S. Detection of ubiquitous weak and impulsive nonthermal emissions from the solar corona. \textit{Astrophys. J.} \textbf{937,} 99 (2022).

\bibitem{Anderson2018}
{Anderson}, M. M. et al. A simultaneous search for prompt radio emission associated with the short GRB 170112A using the all-sky imaging capability of the OVRO-LWA. \textit{Astrophys. J.} \textbf{864,} 22 (2018).

\bibitem{Bougeret2008}
{Bougeret}, J. L. et al. S/WAVES: the radio and plasma wave investigation on the STEREO mission. \textit{Space Sci. Rev.} \textbf{136,} 487--528 (2008).

\bibitem{Fainberg1970}
{Fainberg}, J. \& {Stone}, R. G. Type III solar radio burst storms observed at low frequencies. \textit{Sol. Phys.} \textbf{15,} 222--233 (1970).

\bibitem{Eastwood2010}
{Eastwood}, J. P. et al. On the brightness and waiting-time distributions of a type III radio storm observed by STEREO/WAVES. \textit{Astrophys. J. Lett.} \textbf{708,} L95--L99 (2010).

\bibitem{Cattell2021}
{Cattell}, C. et al. Periodicities in an active region correlated with type III radio bursts observed by Parker Solar Probe. \textit{Astron. Astrophys.} \textbf{650,} A6 (2021).

\bibitem{Harra2021}
{Harra}, L. et al. The active region source of a type III radio storm observed by Parker Solar Probe during encounter 2. \textit{Astron. Astrophys.} \textbf{650,} A7 (2021).

\bibitem{Falla1999}
{Falla}, D. F. \& {Potter}, A. G. The nanoflare model and stellar quiescent radio emission. \textit{Mon. Not. R. Astron. Soc.} \textbf{310,} 784--788 (1999).

\bibitem{Saint-Hilaire2013}
{Saint-Hilaire}, P., {Vilmer}, N. \& {Kerdraon}, A. A decade of solar type III radio bursts observed by the Nan{\c{c}}ay Radioheliograph 1998--2008. \textit{Astrophys. J.} \textbf{762,} 60 (2013).

\bibitem{Morioka2007}
{Morioka}, A. et al. Micro-type III radio bursts. \textit{Astrophys. J.} \textbf{657,} 567--576 (2007).

\bibitem{Crosby1993}
{Crosby}, N. B., {Aschwanden}, M. J. \& {Dennis}, B. R. Frequency distributions and correlations of solar X-ray flare parameters. \textit{Sol. Phys.} \textbf{143,} 275--299 (1993).

\bibitem{Hannah2008}
{Hannah}, I. G. et al. RHESSI microflare statistics. II. X-ray imaging, spectroscopy, and energy distributions. \textit{Astrophys. J.} \textbf{677,} 704--718 (2008).

\bibitem{Parnell2000}
{Parnell}, C. E. \& {Jupp}, P. E. Statistical analysis of the energy distribution of nanoflares in the quiet Sun. \textit{Astrophys. J.} \textbf{529,} 554--569 (2000).

\bibitem{Chhabra2021}
{Chhabra}, S., {Klimchuk}, J. A. \& {Gary}, D. E. Signatures of type III solar radio bursts from nanoflares: modeling. \textit{Astrophys. J.} \textbf{922,} 128 (2021).

\bibitem{deLaNoe1972}
de La No{\"e}, J. \& {Boischot}, A. The type III B burst. \textit{Astron. Astrophys.} \textbf{20,} 55--62 (1972).

\bibitem{Mann2018}
{Mann}, G. et al. Tracking of an electron beam through the solar corona with LOFAR. \textit{Astron. Astrophys.} \textbf{611,} A57 (2018).

\bibitem{Bastian1994}
{Bastian}, T. S. Angular scattering of solar radio emission by coronal turbulence. \textit{Astrophys. J.} \textbf{426,} 774--781 (1994).

\bibitem{Kontar2017b}
{Kontar}, E. P. et al. Imaging spectroscopy of solar radio burst fine structures. \textit{Nat. Commun.} \textbf{8,} 1515 (2017).

\bibitem{Mikic1999}
{Miki{\'c}}, Z., {Linker}, J. A., {Schnack}, D. D., {Lionello}, R. \& {Tarditi}, A. Magnetohydrodynamic modeling of the global solar corona. \textit{Phys. Plasmas} \textbf{6,} 2217--2224 (1999).

\bibitem{Scherrer2012}
{Scherrer}, P. H. et al. The Helioseismic and Magnetic Imager (HMI) investigation for the Solar Dynamics Observatory (SDO). \textit{Sol. Phys.} \textbf{275,} 207--227 (2012).

\bibitem{Lionello2009}
{Lionello}, R., {Linker}, J. A. \& {Miki{\'c}}, Z. Multispectral emission of the Sun during the First Whole Sun Month: magnetohydrodynamic simulations. \textit{Astrophys. J.} \textbf{690,} 902--912 (2009).

\bibitem{Yang2024}
{Yang}, Z. et al. Observing the evolution of the Sun's global coronal magnetic field over 8 months. \textit{Science} \textbf{386,} 76--82 (2024).

\bibitem{baker2023}
{Baker}, D. et al. Observational evidence of S-web source of the slow solar wind. \textit{Astrophys. J.} \textbf{950,} 65 (2023).

\bibitem{Dakeyo2022}
{Dakeyo}, J.-B., {Maksimovic}, M., {D{\'e}moulin}, P., {Halekas}, J. \& {Stevens}, M. L. Statistical analysis of the radial evolution of the solar winds between 0.1 and 1 au and their semiempirical isopoly fluid modeling. \textit{Astrophys. J.} \textbf{940,} 130 (2022).

\bibitem{Halekas2023}
{Halekas}, J. S. et al. Quantifying the energy budget in the solar wind from 13.3 to 100 solar radii. \textit{Astrophys. J.} \textbf{952,} 26 (2023).

\bibitem{Ervin2024}
{Ervin}, T. et al. Characteristics and source regions of slow Alfv{\'e}nic solar wind observed by Parker Solar Probe. \textit{Astrophys. J.} \textbf{975,} 156 (2024).

\bibitem{Bale2016}
{Bale}, S. D. et al. The FIELDS instrument suite for Solar Probe Plus. Measuring the coronal plasma and magnetic field, plasma waves and turbulence, and radio signatures of solar transients. \textit{Space Sci. Rev.} \textbf{204,} 49--82 (2016).

\bibitem{Darnel2022}
{Darnel}, J. M. et al. The GOES-R Solar UltraViolet Imager. \textit{Space Weather} \textbf{20,} e2022SW003044 (2022).

\bibitem{Brueckner1995}
{Brueckner}, G. E. et al. The Large Angle Spectroscopic Coronagraph (LASCO). \textit{Sol. Phys.} \textbf{162,} 357--402 (1995).

\bibitem{Kasper2016}
{Kasper}, J. C. et al. Solar Wind Electrons Alphas and Protons (SWEAP) investigation: design of the solar wind and coronal plasma instrument suite for Solar Probe Plus. \textit{Space Sci. Rev.} \textbf{204,} 131--186 (2016).

\bibitem{Phan2022}
{Phan}, T. D. et al. Parker Solar Probe observations of solar wind energetic proton beams produced by magnetic reconnection in the near-Sun heliospheric current sheet. \textit{Geophys. Res. Lett.} \textbf{49,} e2021GL096986 (2022).

\bibitem{Desai2025}
{Desai}, M. I. et al. Magnetic reconnection{\textendash}driven energization of protons up to {\ensuremath{\sim}}400 keV at the near-Sun heliospheric current sheet. \textit{Astrophys. J. Lett.} \textbf{985,} L38 (2025).

\bibitem{Gosling2006}
{Gosling}, J. T., {McComas}, D. J., {Skoug}, R. M. \& {Smith}, C. W. Magnetic reconnection at the heliospheric current sheet and the formation of closed magnetic field lines in the solar wind. \textit{Geophys. Res. Lett.} \textbf{33,} L17102 (2006).

\bibitem{Yardley2024}
{Yardley}, S. L. et al. Multi-source connectivity as the driver of solar wind variability in the heliosphere. \textit{Nat. Astron.} \textbf{8,} 953--963 (2024).

\bibitem{Lewis2026}
{Lewis}, H. C. et al. Parker Solar Probe observations of a flux rope embedded in a near-Sun heliospheric current sheet magnetic reconnection exhaust. \textit{Astrophys. J.} \textbf{1002,} 125 (2026).

\bibitem{Morioka2015}
{Morioka}, A. et al. Solar micro-type III burst storms and long dipolar magnetic field in the outer corona. \textit{Astrophys. J.} \textbf{808,} 191 (2015).

\bibitem{McComas2016}
{McComas}, D. J. et al. Integrated Science Investigation of the Sun (ISIS): design of the energetic particle investigation. \textit{Space Sci. Rev.} \textbf{204,} 187--256 (2016).

\bibitem{Pulupa2017}
{Pulupa}, M. et al. The Solar Probe Plus Radio Frequency Spectrometer: measurement requirements, analog design, and digital signal processing. \textit{J. Geophys. Res. Space Phys.} \textbf{122,} 2836--2854 (2017).

\bibitem{Meyer-Vernet2017}
{Meyer-Vernet}, N., {Issautier}, K. \& {Moncuquet}, M. Quasi-thermal noise spectroscopy: the art and the practice. \textit{J. Geophys. Res. Space Phys.} \textbf{122,} 7925--7945 (2017).

\bibitem{Gurnett1976}
{Gurnett}, D. A. \& {Anderson}, R. R. Electron plasma oscillations associated with type III radio bursts. \textit{Science} \textbf{194,} 1159--1162 (1976).

\bibitem{Moncuquet2020}
{Moncuquet}, M. et al. First in situ measurements of electron density and temperature from quasi-thermal noise spectroscopy with Parker Solar Probe/FIELDS. \textit{Astrophys. J. Suppl. Ser.} \textbf{246,} 44 (2020).

\bibitem{Brooks2015}
{Brooks}, D. H., {Ugarte-Urra}, I. \& {Warren}, H. P. Full-Sun observations for identifying the source of the slow solar wind. \textit{Nat. Commun.} \textbf{6,} 5947 (2015).

\bibitem{Harra2008}
{Harra}, L. K. et al. Outflows at the edges of active regions: contribution to solar wind formation? \textit{Astrophys. J. Lett.} \textbf{676,} L147--L150 (2008).

\bibitem{Fisk2003}
{Fisk}, L. A. Acceleration of the solar wind as a result of the reconnection of open magnetic flux with coronal loops. \textit{J. Geophys. Res. Space Phys.} \textbf{108,} 1157 (2003).

\bibitem{Sheeley1997}
{Sheeley}, N. R. et al. Measurements of flow speeds in the corona between 2 and 30 $R_{\odot}$. \textit{Astrophys. J.} \textbf{484,} 472--478 (1997).

\bibitem{WangY1998}
{Wang}, Y.-M. et al. Origin of streamer material in the outer corona. \textit{Astrophys. J. Lett.} \textbf{498,} L165--L168 (1998).

\bibitem{Drake2025}
{Drake}, J. F. et al. Magnetic reconnection in solar flares and the near-Sun solar wind. \textit{Space Sci. Rev.} \textbf{221,} 27 (2025).

\bibitem{Oka2026}
{Oka}, M. et al. Universality of the scaling law for particle energization in collisionless plasmas. \textit{Astrophys. J.} \textbf{1000,} 267 (2026).

\bibitem{Hong2017}
{Hong}, J., {Jiang}, Y., {Yang}, J., {Li}, H. \& {Xu}, Z. Minifilament eruption as the source of a blowout jet, C-class flare, and type-III radio burst. \textit{Astrophys. J.} \textbf{835,} 35 (2017).

\bibitem{Sterling2020}
{Sterling}, A. C., {Moore}, R. L., {Panesar}, N. K. \& {Samanta}, T. Possible evolution of minifilament-eruption-produced solar coronal jets, jetlets, and spicules, into magnetic-twist-wave {\textquotedblleft}switchbacks{\textquotedblright} observed by the Parker Solar Probe (PSP). \textit{J. Phys. Conf. Ser.} \textbf{1620,} 012020 (2020).

\bibitem{Kasper2019}
{Kasper}, J. C. et al. Alfv{\'e}nic velocity spikes and rotational flows in the near-Sun solar wind. \textit{Nature} \textbf{576,} 228--231 (2019).

\bibitem{Dulk1978}
{Dulk}, G. A. \& {McLean}, D. J. Coronal magnetic fields. \textit{Sol. Phys.} \textbf{57,} 279--295 (1978).

\bibitem{Gary2023}
{Gary}, D. et al. Frequency Agile Solar Radiotelescope. \textit{Bull. Am. Astron. Soc.} \textbf{55,} 123 (2023).

\bibitem{Taylor2012}
{Taylor}, G. B. et al. First light for the first station of the Long Wavelength Array. \textit{J. Astron. Instrum.} \textbf{1,} 1250004 (2012).

\bibitem{Davis2025}
{Davis}, I. et al. A dedicated system for coordinated radio and optical monitoring of the space weather of young, solar-type stars. \textit{Astrophys. J.} \textbf{993,} 82 (2025).

\bibitem{Kosogorov2025}
{Kosogorov}, N. et al. Implementing continuous all-sky monitoring with the OVRO-LWA to identify prompt and precursor counterparts of gravitational wave events. \textit{Astrophys. J.} \textbf{985,} 265 (2025).

\bibitem{Eastwood2019}
{Eastwood}, M. W. et al. The 21 cm power spectrum from the cosmic dawn: first results from the OVRO-LWA. \textit{Astron. J.} \textbf{158,} 84 (2019).

\bibitem{Plant2022}
{Plant}, K., {Romero-Wolf}, A., {Carvalho}, W., {Belov}, K. \& {Hallinan}, G. Updates from the OVRO-LWA: commissioning a full-duty-cycle radio-only cosmic ray detector. \textit{Proc. Sci.} \textbf{395,} 204 (2022).

\bibitem{ChenX2025}
{Chen}, X. et al. Measuring the magnetic field of a coronal mass ejection from the low to middle corona. \textit{Astrophys. J. Lett.} \textbf{990,} L50 (2025).

\bibitem{Mondal2025a}
{Mondal}, S. et al. Possible first detection of gyroresonance emission from a coronal mass ejection in the middle corona. \textit{Astrophys. J.} \textbf{992,} 143 (2025).

\bibitem{Mondal2025b}
{Mondal}, S. et al. Enigmatic centi-SFU and mSFU nonthermal radio transients detected in the middle corona. \textit{Astrophys. J.} \textbf{994,} 254 (2025).

\bibitem{ZhangP2025}
{Zhang}, P. et al. Probing the turbulent corona and heliosphere using radio spectral imaging observation during the solar conjunction of the Crab Nebula. \textit{Astrophys. J.} \textbf{992,} 128 (2025).

\bibitem{offringa-wsclean-2014}
Offringa, A. R. et al. WSClean: an implementation of a fast, generic wide-field imager for radio astronomy. \textit{Mon. Not. R. Astron. Soc.} \textbf{444,} 606--619 (2014).

\bibitem{2020SciPy-NMeth}
Virtanen, P. et al. {SciPy} 1.0: fundamental algorithms for scientific computing in Python. \textit{Nat. Methods} \textbf{17,} 261--272 (2020).

\bibitem{Nita2010}
{Nita}, G. M. \& {Gary}, D. E. The generalized spectral kurtosis estimator. \textit{Mon. Not. R. Astron. Soc.} \textbf{406,} 60--64 (2010).

\bibitem{Bradley2022}
Bradley, L. et al. astropy/photutils: 1.5.0. Zenodo \url{https://doi.org/10.5281/zenodo.6825092} (2022).

\bibitem{Mercier2015}
{Mercier}, C. \& {Chambe}, G. Electron density and temperature in the solar corona from multifrequency radio imaging. \textit{Astron. Astrophys.} \textbf{583,} A101 (2015).

\bibitem{Page2022}
{Page}, B. et al. The $l = 2$ spherical harmonic expansion coefficients of the sky brightness distribution between 0.5 and 7 MHz. \textit{Astron. Astrophys.} \textbf{668,} A127 (2022).

\bibitem{Welch1967}
{Welch}, P. D. The use of fast Fourier transform for the estimation of power spectra: a method based on time averaging over short, modified periodograms. \textit{IEEE Trans. Audio Electroacoust.} \textbf{15,} 70--73 (1967).

\bibitem{Harris2020}
Harris, C. R. et al. Array programming with {NumPy}. \textit{Nature} \textbf{585,} 357--362 (2020).

\bibitem{astropy2022}
{Astropy Collaboration} et al. The {Astropy} project: sustaining and growing a community-oriented open-source project and the latest major release (v5.0) of the core package. \textit{Astrophys. J.} \textbf{935,} 167 (2022).

\bibitem{sunpy_community2020}
{The SunPy Community} et al. The SunPy project: open source development and status of the version 1.0 core package. \textit{Astrophys. J.} \textbf{890,} 68 (2020).

\bibitem{Stansby2020}
Stansby, D., Yeates, A. \& Badman, S. T. {pfsspy}: a {Python} package for potential field source surface modelling. \textit{J. Open Source Softw.} \textbf{5,} 2732 (2020).

\bibitem{vanderWalt2014}
van der Walt, S. et al. {scikit-image}: image processing in {Python}. \textit{PeerJ} \textbf{2,} e453 (2014).

\end{thebibliography}
\end{document}